\documentclass[journal]{IEEEtran}

\usepackage{amsmath,amssymb,amsthm,bm}
\usepackage{cite}
\usepackage{graphicx}
\usepackage{xcolor}
\usepackage{booktabs}
\usepackage{subcaption}
\newtheorem{lemma}{Lemma}
\newtheorem{theorem}{Theorem}
\newtheorem{proposition}{Proposition}
\newtheorem{corollary}{Corollary}
\newtheorem{remark}{Remark}

\newcommand{\re}{r_{\mathrm{e}}}
\newcommand{\wF}{\omega_{\mathrm{F}}}
\newcommand{\fo}{f_{\mathrm{o}}}
\newcommand{\Tu}{T_{\mathrm{u}}}

\newcommand{\Es}{E_{\mathrm{s}}}

\newcommand{\phiu}{\phi_{\mathrm{u}}}
\newcommand{\thmin}{\theta_{\min}}

\newcommand{\vsat}{v_{\mathrm{sat}}}

\newcommand{\setN}{\mathcal{N}}
\newcommand{\jj}{\jmath}
\newcommand{\E}{\mathbb{E}}

\newcommand{\cdf}[1]{F_{#1}}
\newcommand{\pdf}[1]{f_{#1}}

\begin{document}

\title{Performance Analysis of Wideband LEO Satellite Systems Under Residual Doppler Effect}

\author{Khaled~Humadi,~\IEEEmembership{Member,~IEEE,}
        ~Gunes~Karabulut-Kurt,~\IEEEmembership{Senior~Member,~IEEE}, and ~Marco~Di~Renzo,~\IEEEmembership{Fellow,~IEEE}%
\thanks{This work  was supported by the Tier 1 Canada Research Chair program.

Khaled Humadi and  Gunes Karabulut Kurt are with the Department of Electrical Engineering, Polytechnique Montr\'eal, Montr\'eal, H3T 0A3, Canada, (email: khaled.humadi@polymtl.ca and gunes.kurt@polymtl.ca). 

M. Di Renzo is with CNRS and CentraleSup\'elec - Univ. Paris-Saclay, Institute of Electronics and Digital Technologies (IETR), Avenue de la Boulaie, 35576 Cesson-S\'evign\'e, France (marco.direnzo@centralesupelec.fr), and with King's College London, Department of Engineering - Centre for Telecommunications Research, WC2R 2LS London, United Kingdom (marco.di\_renzo@kcl.ac.uk).}
\vspace{-0.4cm}
}

\maketitle

\begin{abstract}
Wideband low-Earth-orbit (LEO) satellite systems combine wide-area coverage
with high-rate and reliable data delivery, making them a key enabler of
seamless global connectivity. Their performance, however, is impaired by the
severe Doppler effect caused by the high orbital velocity. Hence, even under ideal per-user Doppler compensation at the
carrier frequency, a residual Doppler offset that grows with the spectral distance from the center
remains and produces a nonuniform intercarrier interference  across
the band. 
In this paper, we develop a statistical framework to characterize the impact of residual Doppler on the performance of wideband orthogonal frequency-division multiplexing (OFDM)-based LEO satellite systems. Specifically, we introduce a new satellite-track-aligned coordinate system that preserves the statistical dependence between the instantaneous and minimum satellite–user central angles and derive the joint distribution of the user coordinates over a spherical coverage region. Based on this framework, we derive analytical expressions for the distribution of the  carrier-to-interference (C/I) ratio   and develop computationally efficient approximations using two-dimensional Gauss–Legendre quadrature.  Furthermore, we characterize the user experiencing the maximum residual Doppler and derive analytical expressions for its C/I distribution and ergodic spectral efficiency (SE). The analysis reveals that residual Doppler drives the system into an interference-limited regime at high signal-to-noise ratios (SNRs). Monte Carlo simulations validate the analytical expressions and quantify the impact of the spectral distance from the center, size of the coverage cell, and satellite position on system performance. The results further demonstrate that the effectiveness of reducing the cell size in mitigating residual Doppler  depends on the instantaneous satellite position, highlighting the importance of geometry-aware transmission strategies for future wideband LEO satellite systems.
\end{abstract}


%
%

\section{Introduction}
\label{sec:intro}

\IEEEPARstart{L}{ow}-Earth-orbit (LEO) satellite constellations have become a
central component of the non-terrestrial networks (NTNs) envisioned for
5G-Advanced and 6G, offering global coverage, low latency, and resilience
that terrestrial infrastructure alone cannot provide
\cite{3gpp38811,abdelsadek2023future,darwish2022leo}. 
Operating at altitudes of a few hundred to roughly two thousand kilometers, LEO satellites reduce the round-trip propagation delay from hundreds of milliseconds to a few
milliseconds and the free-space path loss by about 25–35 dB  relative to geostationary systems, which brings direct links to low-gain and handheld terminals within reach  \cite{kodheli2021satellite,giordani2021ntn}.
Commercial deployments now comprise thousands of satellites, and 3GPP has
incorporated NTN into the 5G New Radio (NR) specifications from Release~17 onward,
defining the architecture, the  frequency bands, and the timing and
frequency offset compensation  that a  waveform requires in
order to operate over a fast-moving satellite \cite{3gpp38811,3gpp38821}.

Another driver of the current interest in LEO systems is bandwidth. Moving
from the congested L- and S-bands to the Ka-band and, prospectively, to the
Q/V-bands makes bandwidth allocations of hundreds of megahertz to several
gigahertz available, and the aggregate throughput of a constellation
scales accordingly \cite{perezneira2019hts,leyvamayorga2020leo}. Since the
achievable rate grows linearly with bandwidth but only logarithmically with
transmit power, and since the power available on satellite is
tightly constrained, this spectrum is the most direct route to the
multi-gigabit throughputs targeted by high-throughput satellite
systems \cite{perezneira2019hts}.  
These benefits are obtained at the price of severe channel dynamics. With
orbital velocities on the order of $7.5$\,km/s, the Doppler shift experienced
by a ground user is large, rapidly time varying, and strongly dependent on
the user position within the satellite serving beam. The 3GPP NTN framework
therefore assumes that the Doppler shift is pre-compensated on a per-user
basis using the satellite ephemeris and the user position, and the correction
is applied as a frequency offset at the carrier frequency
\cite{3gpp38811,3gpp38821}.

Several studies have characterized the Doppler shift in satellite links
directly from the underlying orbital geometry. Building on
early analyzes of non-geosynchronous links \cite{vilar1991analysis}, the
dependence of the Doppler shift on the orbital parameters and the user
elevation was established in \cite{ali1998doppler}, which obtained the
Doppler profile of a pass. Its central observation is that the instantaneous Doppler is
governed jointly by the satellite--user central angle and by the minimum
value that this angle obtained over the pass. Statistical characterization was later built on this geometry, where the
Doppler magnitude at a random user was characterized by stochastic geometry
under a flat-Earth approximation in \cite{khan2020stochastic}, and the
maximum Doppler over a pass in \cite{alhourani2024doppler}. The authors in  \cite{tanash2025statistical} model the beam footprint
as a spherical cap and derive the distributions of the Doppler magnitude across uniformly distributed users. In \cite{kodheli2019uplink}, an uplink scheduling technique was proposed for
a LEO satellite system to mitigate the level of the differential Doppler. In 
\cite{tanash2026performance}, the authors extended the analysis to the residual 
Doppler due to location sensing errors at users served by the same beam and quantified how inaccurate
user localization degrades the accuracy of the compensation and hence the coverage performance. 
The residual offset characterized in \cite{tanash2026performance} is common to all frequency bands, so
the frequency-dependent residual Doppler induced by the wideband time scaling is absent. 
Moreover, the Doppler depends jointly on the instantaneous and minimum
satellite--user central angles, which are statistically dependent. In
\cite{tanash2025statistical,tanash2026performance}, the minimum angle is either averaged as if it were
independent of the instantaneous angle or, in the tractable results, fixed
at its value at the cell center. Both approaches ignore this dependence, and
fixing the minimum angle not only constrains the range of the instantaneous
angle but also affects its distribution.

The performance analysis of LEO satellite networks has been widely studied
in the literature, mainly through stochastic geometry. For example,
tractable coverage expressions were obtained in \cite{park2023tractable} by
modeling the satellite positions as a binomial point process on a
sphere, which accurately reproduces the behavior of deterministic Walker
constellations. Building on this framework, the authors in
\cite{ru2026coverage} derived the outage probability and average data rate
of follower-based satellite clusters, while \cite{okati2022nonhomogeneous}
accounted for the latitude-dependent satellite density of nonhomogeneous
constellations. Similarly, the coverage probability and transmission rate of
multiple-layer LEO Internet-of-Things constellations under Rician fading
were studied in \cite{ying2026modeling}, and the local delay of
mega-constellations was characterized in \cite{zhang2026localdelay}. However,
these works treat the link as Doppler-free or assume the Doppler shift is
perfectly compensated, and hence the residual Doppler impairment and its resulting interference are not considered.

In orthogonal frequency-division
multiplexing (OFDM)  any frequency misalignment between transmitter and receiver
destroys the orthogonality among subcarriers, resulting in harmful
intercarrier interference (ICI). Two models of this misalignment dominate the
literature. The carrier frequency offset model assumes a common normalized
offset that displaces all subcarriers identically  \cite{pollet1995ber}. The Doppler-spread model
instead assumes a channel that varies randomly within an OFDM symbol
according to a Jakes spectrum, and the associated ICI power and performance
loss were analyzed in \cite{russell1995interchannel,wang2006performance}. Closest to the present setting, \cite{zhang2026sagin} analyzes the bit error
rate of a space--air--ground integrated network under residual
Doppler due to multipath, following Jakes' model. 
None of these models characterizes the residual Doppler due to wideband transmission. In fact,  the Doppler shift is proportional to the absolute frequency of each spectral
component rather than common to all of them. 
In narrowband channels, the Doppler effect can be considered a common frequency
offset, so this distinction has been ignored. 
Over the gigahertz-scale bandwidths that motivate Ka- and V-band
LEO systems it is not negligible.  Compensation at a single reference
frequency leaves a residual offset that varies across the band, growing toward the band edges. The resulting ICI is
therefore nonuniform in frequency, a structure that neither a single 
offset nor a stationary Doppler spectrum reproduces.

To the best of our knowledge, the residual wideband Doppler and its impact
on the carrier-to-interference (C/I) ratio and spectral
efficiency (SE) over the coverage cell have not been
characterized in the literature. This paper treats the
wideband Doppler scaling, rather than a single Doppler shift, as the primary
impairment of a LEO-to-terrestrial OFDM downlink. Then, it  statistically
characterizes the resulting  C/I and SE over a coverage cell, while preserving the exact dependence between
the instantaneous and minimum satellite--UE central angles. The main contributions are as
follows.
\begin{itemize}
\item We introduce a satellite-track-aligned coordinate system, where the
residual Doppler scaling magnitude is an elementary function of the user
equipment (UE) coordinates. We then derive the joint distribution of the UE
coordinates over the spherical coverage cell. In the proposed model, the
dependence between the instantaneous and the minimum central angles is
preserved exactly. Hence, unlike
\cite{tanash2025statistical,tanash2026performance}, the minimum central
angle is neither fixed at a cell-wide value nor treated as independent of
the instantaneous angle.

\item We derive the cumulative distribution function (CDF) of the C/I under the residual Doppler effect, first conditioned on the UE location and then averaged over the coverage
cell, for satellite tracks that pass through, cross, or outside the coverage cell.
The provided expressions are then approximated in a computationally efficient
form using two-dimensional Gauss--Legendre quadrature that
converges to the exact result as the nodes number grows.

\item We identify the location of the UE that experiences the maximum
residual Doppler. 
This reduces to a one-dimensional search along the cell boundary, and closed-form expressions are obtained for the maximum Doppler scaling when the ground track passes through the cell center or the satellite is at its closest approach. The corresponding worst-case C/I distribution is then derived.
\item We derive the ergodic SE of the maximum-Doppler UE and show that the
residual Doppler imposes a finite SE saturation that cannot be overcome by
increasing the transmit power. This saturation is determined by the cell
angular radius and the satellite position along its track.

\item Monte Carlo simulations based on the exact three-dimensional
satellite--UE geometry validate the analysis. The results show that the
residual Doppler significantly degrades the  C/I as the spectral distance from the band center increases. Furthermore, the results show that reducing the cell size mitigates this degradation only when the
satellite is near its closest approach to the cell.
\end{itemize}

The remainder of this paper is organized as follows.
Section~\ref{sec:model} presents the system model, including the track-aligned
geometry, the wideband residual Doppler scaling, the OFDM signal model, and
the channel model. Section~\ref{sec:doppler} derives the joint spatial
distribution of the track-aligned UE coordinates.
Section~\ref{sec:ci} characterizes the C/I under the residual Doppler effect. Section~\ref{sec:SE_worst} derives the ergodic
SE for a UE with maximum Doppler. Section~\ref{sec:results} presents numerical results,
and Section~\ref{sec:conclusion} concludes the paper.

\section{System Model}
\label{sec:model}

\subsection{Network Geometry and Track-Aligned Coordinates}
\label{sec:geometry}

\begin{figure*}[!t]
\centering
\includegraphics[width=2\columnwidth]{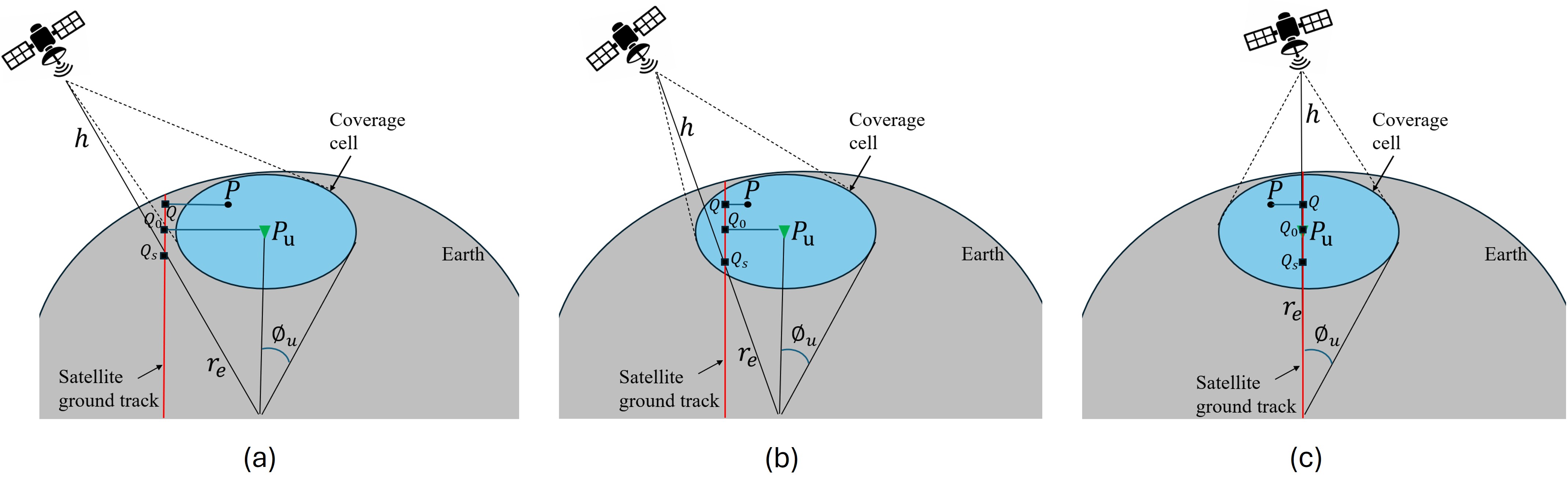}
\caption{
Network geometry and track-aligned coordinates. The coverage cap is
centered at $P_{\mathrm{u}}$ with angular radius $\phiu$; the satellite
ground track $\mathcal{G}$ is a great circle, $Q_{0}$ is its closest point to
$P_{\mathrm{u}}$, and $\delta=\angle(P_{\mathrm{u}},Q_{0})$ is its minimum central angle. The figures show
(a) $\delta>\phiu$, (b) $0<\delta<\phiu$, and (c) $\delta=0$. A UE at $P$ has
projection $Q$ on $\mathcal{G}$, cross-track coordinate $u=\angle(P,Q)$, and
along-track coordinate $v=\angle(Q_{0},Q)$. The satellite
subpoint $Q_{\mathrm{s}}$ is at along-track coordinate $v_{\mathrm{sat}}$, so
the instantaneous satellite--UE along-track separation is
$v-v_{\mathrm{sat}}$.
\vspace{-0.3cm}
}
\label{fig:geometry}
\end{figure*}

We consider the downlink of a wideband LEO satellite serving stationary or
slowly moving ground UEs through an OFDM waveform. Let $\re$ denote the Earth radius, $h$ the
satellite altitude, and $\wF$ the satellite angular velocity relative to the
rotating Earth, i.e., the effective angular rate of the subsatellite point in
the Earth-centered Earth-fixed (ECEF) frame. Over a single pass the satellite ground
track, denoted by $\mathcal{G}$, is modeled as a great circle traversed at the constant
rate $\wF$, which is the standard first-order model for a near-circular orbit
and is accurate over the few minutes during which a given cell is served\cite{maral2020satellite}. 
The satellite serves a ground cell through an Earth-fixed spot
beam. UEs are assumed uniformly distributed over the cell, which is modeled as a spherical cap denoted by $\mathcal{C}(P_{\mathrm{u}},\phiu)$, where $P_{\mathrm{u}}$ is the cell center and $\phiu$ is its angular radius,  as
shown in Fig.~\ref{fig:geometry}. The area of  $\mathcal{C}(P_{\mathrm{u}},\phiu)$ is

\begin{equation}
A_{\mathrm{u}}=2\pi\re^{2}(1-\cos\phiu).
\label{eq:Au}
\end{equation}

To describe the position of a UE relative to the satellite ground track, we adopt a track-aligned coordinate system. Let $Q_{0}$ be the point of $\mathcal{G}$
closest to the cell center $P_{\mathrm{u}}$, which we take as the origin of
the along-track coordinate, and  $Q_{\mathrm{s}}$ denotes the subsatellite point as shown in Fig.~\ref{fig:geometry}. Then, the minimum central angle from the cell center to
$\mathcal{G}$, denoted as $\delta$ and the satellite along-track coordinate, denoted as $v_{\mathrm{sat}}$, are defined as 
\begin{equation}
\delta=\angle(P_{\mathrm{u}},Q_{0})\qquad v_{\mathrm{sat}}=\angle(Q_{0},Q_{\mathrm{s}}).
\label{eq:delta_def}
\end{equation}
For a UE at $P$, let $Q$ be its closest point on $\mathcal{G}$, and define
\begin{equation}
u=\angle(P,Q),\qquad v=\angle(Q_{0},Q),
\label{eq:uv_def}
\end{equation}
where $u$ is the magnitude of the cross-track angular separation of
the UE from the track and $v$ is the signed along-track angular coordinate of
the UE projection $Q$, measured from $Q_{0}$. The pair $(u,v)$ represents the coordinates of the UE at point $P$. This  
coordinate system is used throughout the paper. 
Now, $\delta$ and $v_{\mathrm{sat}}$  determine the location of the satellite track and its  instantaneous subpoint on the track with respect to the cell center. On the other hand, $u$ and $v$ represent the cross-track and along-track coordinates of a UE located at the point $P$ on the cell. For random UE location,  $u$ and $v$ are random. 

A UE separated from the subsatellite point by a central angle $\theta$ sees the satellite above its horizon only if $\cos\theta > q$, where
\begin{equation}
q=\frac{\re}{\re+h}.
\label{eq:q}
\end{equation}
The entire cell is served at the considered instant only if the
farthest cap point is visible, which, by  $\cos\theta=\cos u\,\cos(v-v_{\mathrm{sat}})$  and the cap
geometry, is the condition
\begin{equation}
\cos\delta\,\cos v_{\mathrm{sat}}\;>\;q\cos\phiu+\sqrt{1-q^{2}}\,\sin\phiu .
\label{eq:visibility}
\end{equation}
Besides being required for the cell to be visible, \eqref{eq:visibility} is
the condition under which the Doppler analysis of the next section is
carried out. It implies
$\delta+\phiu<\cos^{-1}q\ \le\ \frac{\pi}{2}$,
so every UE of the cell lies at cross-track distance $u\le\delta+\phiu$ below
 the horizon limit, and the cap lies in the minor-cap regime. 

\vspace{-0.3cm}
\subsection{Wideband Residual Doppler Scaling}
\label{sec:doppler_factor}

The Doppler effect induces a time scaling of the transmitted waveform. If the transmitted signal is  $s(t)$, it will be received as $s\big((1+\eta)t\big)$, where $\eta$ is the  dimensionless Doppler scaling factor, equal to the ratio of the range rate to the speed of light with  $\eta>0$ when the satellite approaches the UE and $\eta<0$ when it recedes. 
Now consider an OFDM signal with discrete Fourier transform  (DFT) size $N$, useful symbol duration $\Tu$, and subcarrier spacing $\Delta f=1/\Tu$. The frequency of the $n$th active subcarrier is
\begin{equation}
f_{n}=\fo+n\Delta f,\quad n\in\setN=\Big\{-\frac{N}{2},\dots,0,\dots,\frac{N}{2}-1\Big\}.
\label{eq:fn}
\end{equation}
 Under the time scaling $(1+\eta)$, the  frequency of the $n$th subcarrier is shifted from $f_n$ to $(1+\eta)f_{n}$. After compensating the Doppler shift $\eta\fo$ at the carrier frequency, the residual Doppler at the $n$th subcarrier, denoted by $\Delta\psi_{n}$, is
\begin{equation}
\Delta\psi_{n}=\eta f_{n}-\eta\fo=\eta\,n\,\Delta f.
\label{eq:residual}
\end{equation}
Thus, even under ideal compensation at $\fo$, the residual Doppler vanishes at the center subcarrier and grows linearly with the spectral distance from the band center. The normalized residual frequency offset is $\Delta\psi_{n}/\Delta f=\eta n$. 
\vspace{-0.2cm}
\subsection{OFDM Signal Model and Residual Doppler-Induced ICI}
\label{sec:ofdm}

To characterize the impact of the residual Doppler on subcarrier orthogonality and the resulting ICI, we consider the baseband representation of a wideband OFDM signal. Let $d_k,\; k\in \setN$ denote independent unit-power transmitted data symbols. The transmitted baseband OFDM symbol is
\begin{equation}
s(t)=\frac{1}{\sqrt{N}}\sum_{k\in\setN}\sqrt{2\Es}\,d_{k}\,e^{\jj2\pi k\Delta f t},\qquad 0\le t<\Tu,
\label{eq:ofdm}
\end{equation}
where $\Es$ is the symbol energy. The cyclic prefix is assumed long enough to remove intersymbol interference. After compensation of the Doppler shift at $\fo$, the tone transmitted on subcarrier $k$ appears at baseband frequency $(1+\eta)k\Delta f$. With an $N$-point DFT receiver, the contribution of subcarrier $k$ to the $n$th DFT bin is weighted by
\begin{equation}
C_{n,k}(\eta)=\frac{1}{N}\sum_{p=0}^{N-1}e^{\jj\frac{2\pi}{N}\left[(1+\eta)k-n\right]p}
= D_{N}\big(k-n+\eta k\big),
\label{eq:Cnk}
\end{equation}
where $D_{N}(x)=\dfrac{\sin(\pi x)}{N\sin(\pi x/N)}\,e^{\jj\pi x(N-1)/N}$ is the Dirichlet kernel. Since $k-n$ is an integer, the exact leakage power coefficients are
\begin{align}
a_{n,k}(\eta)&=|C_{n,k}(\eta)|^{2}
=\frac{\sin^{2}(\pi\eta k)}{N^{2}\sin^{2}\!\big(\tfrac{\pi}{N}[k-n+\eta k]\big)},\ k\neq n,
\label{eq:ank}
\end{align}
and, for the desired subcarrier,
\begin{align}
a_{n,n}(\eta)&=\frac{\sin^{2}(\pi\eta n)}{N^{2}\sin^{2}(\pi\eta n/N)}, 
\label{eq:ann}
\end{align}
where $a_{0,0}(\eta)=1$. The received symbol at subcarrier $n$ is 
\begin{equation}
\hat{d}_{n}=\sqrt{P_{\rm s}\beta}\,\Bigg(C_{n,n}(\eta)h_{n}d_{n}+\sum_{\substack{k\in\setN\\k\neq n}}C_{n,k}(\eta)h_{k}d_{k}\Bigg)+z_{n},
\label{eq:rx}
\end{equation}
where $P_{\rm s}$ is the transmit power per subcarrier, set by $\Es$ and $N$ in \eqref{eq:ofdm}, $\beta$ is the large-scale power gain of the satellite-to-UE link, $h_{n}$ and $h_k$ are the unit-power small-scale fading coefficients at the $n$th and $k$th subcarriers, both specified in Section~\ref{sec:channel}, and $z_{n}\sim\mathcal{CN}(0,\sigma_z^2)$ is the additive noise with $\sigma_z^2=N_0\Delta f$, where $N_0$ is the noise power spectral density. Equation \eqref{eq:rx} shows that the Doppler scaling attenuates the desired term through $a_{n,n}(\eta)\le1$ and creates ICI through $a_{n,k}(\eta)$, $k\neq n$. 

\vspace{-0.3cm}
\subsection{Channel Model}
\label{sec:channel}

The channel between the satellite and a UE comprises a large-scale pathloss and a small-scale fading. The large-scale power gain, $\beta$,  accounts for the free-space path loss, the atmospheric absorption, and the antenna gains \cite{3gpp38811,park2023tractable}. 
Since the free-space path loss scales with $f_n^2$ and $|f_n-\fo|\le B/2$ with $B=N\Delta f\ll\fo$, its frequency dependence only scales the subcarrier magnitudes by at most $(1+B/(2\fo))^{2}$, i.e., below $0.23$\,dB for $B/\fo\le0.05$.
This magnitude variation is negligible and preserves orthogonality, so $\beta$ can be treated as constant over all subcarriers.

For the small-scale fading,  we adopt Nakagami-$m$ fading, under which the normalized power gain $g_k=|h_k|^2$ has the  probability density function (PDF)
\begin{equation}
\pdf{g}(x)=\frac{m^m x^{m-1}}{\Gamma(m)}e^{-mx},\qquad x\geq 0,
\label{eq:nakagami}
\end{equation}
where $m\geq 1/2$ and $\mathbb{E}[g_k]=1$. This model captures the LoS-dominated fading of satellite links ($m>1$), includes Rayleigh fading as the special case $m=1$, and closely approximates the shadowed-Rician model \cite{lee2025clustered}, while keeping the analysis tractable. It is hence widely adopted in analytical studies of LEO networks \cite{park2023tractable,okati2022nonhomogeneous,yang2025noma,zhang2026localdelay}. We further assume that $g_k$ are i.i.d. across subcarriers \cite{wang2006performance}. This holds when the subcarrier separation exceeds the channel coherence bandwidth. Since $\mathbb{E}[g_k]=1$, the average received power per subcarrier is fully captured by $P_{\rm s}\beta$. 

\section{Statistical Characterization of the Residual Wideband Doppler}
\label{sec:doppler}
\subsection{Doppler Scaling Magnitude}
 To analyze the system performance under the effect of residual Doppler, we first characterize the Doppler scaling magnitude using the proposed track-aligned coordinates.  
In the following lemma, we provide an expression for the Doppler scaling magnitude $\zeta=|\eta|$ for a given UE located at the coordinates $(u, v)$.
\begin{lemma}
\label{lem_zeta}
Using the track-aligned coordinate system, for a subsatellite point at $(0,\vsat)$, the Doppler scaling magnitude at a UE located at $(u,v)$ is expressed as
\begin{equation}
\zeta(u,v;\vsat)=\varrho\,\frac{\cos u\,\big|\sin(v-\vsat)\big|}{\sqrt{1+q^2-2q\cos u\cos(v-\vsat)}},
\label{eq:zeta_uv}
\end{equation}
where  $\varrho=\re\wF/c$ and $c$ is the speed of light and $\wF$ is the satellite’s angular velocity in the ECEF frame.
\end{lemma}
\begin{proof}
Let $\theta$ and $\thmin$ denote the instantaneous and the minimum satellite--UE central angles over the pass, respectively. Following \cite{ali1998doppler,tanash2025statistical}, the Doppler scaling magnitude is
\begin{equation}
\zeta(\theta,\theta_{\text{min}})=\varrho\,\frac{\sqrt{\cos^2\thmin-\cos^2\theta}}{\sqrt{1+q^2-2q\cos\theta}}.
\label{eq_zeta2}
\end{equation}
Mapping to the track-aligned  coordinates, we have $\cos\theta=\cos u\,\cos(v-v_{\rm sat})$ and $\cos\theta_{\text{min}}=\cos u$. Applying this in \eqref{eq_zeta2} gives the expression in \eqref{eq:zeta_uv}.
\end{proof}
For a UE located at ($u,v$) and a subsatellite point at (0, $v_{\rm sat}$), the magnitude of the residual Doppler at the $n$th subcarrier is
\begin{equation}
|\Delta\psi_{n}| = |n|\,\Delta f\, \zeta(u,v;\vsat) .
\label{eq:residual_mag}
\end{equation}
Since $|\Delta\psi_{n}|$ is a deterministic scaling of $\zeta(u,v;\vsat)$, the distribution of $|\Delta\psi_{n}|$ for every $n\neq0$ follows immediately from that of $\zeta(u,v;\vsat)$. 
The network is assumed to know the serving-satellite ephemeris and the UE position with sufficient accuracy to compensate $\eta\fo$ on a per-user basis. Hence the inter-user differential Doppler studied in \cite{tanash2026performance} is not the impairment of interest in this work. 

%
%
\subsection{Joint Distribution of the Track-Aligned Coordinates}
\label{sec:joint}

The residual Doppler scaling magnitude in \eqref{eq:zeta_uv} depends jointly on the cross-track $u$ and along-track $v$ positions of the UE. We therefore need to derive the joint  distribution of   $u$ and $v$, which are dependent, for a given satellite ground track. 
For every $u>0$, the pair $(u,v)$ does not, in general, identify a unique
point on the Earth. Instead, it represents two points located at the same
cross-track distance on opposite sides of the ground track. We denote them
by $P_1(u,v)$ and $P_2(u,v)$, with $P_1(u,v)$ on the same side of the track as
$P_{\rm u}$ and $P_2(u,v)$ on the opposite side. These two points must be retained
separately because one, both, or neither may lie inside the coverage cap.
Let 
$\mathbf p_i(u,v)$ denotes the UE Earth-centered unit position vector,
$\tau_i(u,v)$ its central angle from $P_{\rm u}$,
$\Lambda_i(u)$ the corresponding cell-boundary threshold, and
$\alpha_i(u)$ the resulting along-track half-width, for $i\in\{1,2\}$.

To make the geometry explicit, rotate the  coordinate system
so that $\mathcal G$ is the equator and $Q_0=(1,0,0)$. Then
\begin{subequations}
\label{eq:P12_vectors}
\begin{align}
\mathbf p_{\rm u}
&=
\begin{bmatrix}
\cos\delta&0&\sin\delta
\end{bmatrix}^{\mathsf T},
\label{eq:pu_vector}\\
\mathbf p_1(u,v)
&=
\begin{bmatrix}
\cos u\cos v&\cos u\sin v&\sin u
\end{bmatrix}^{\mathsf T},
\label{eq:p1_vector}\\
\mathbf p_2(u,v)
&=
\begin{bmatrix}
\cos u\cos v&\cos u\sin v&-\sin u
\end{bmatrix}^{\mathsf T}.
\label{eq:p2_vector}
\end{align}
\end{subequations}
The corresponding physical position vectors are $\re\mathbf p_{\rm u}$, $\re\mathbf p_1(u,v)$, and $\re\mathbf p_2(u,v)$. Hence, if $\tau_i(u,v)$ is the central angle from $P_{\rm u}$ to
$P_i(u,v)$, the dot product
$\cos\tau_i(u,v)=\mathbf p_{\rm u}^{\mathsf T}\mathbf p_i(u,v)$ gives
\begin{subequations}
\label{eq:psi12}
\begin{align}
\cos\tau_1(u,v)
&=\phantom{-}\sin u\sin\delta+\cos u\cos\delta\cos v,
\label{eq:psi1}\\
\cos\tau_2(u,v)
&=-\sin u\sin\delta+\cos u\cos\delta\cos v.
\label{eq:psi2}
\end{align}
\end{subequations}
A point belongs to the coverage cell only if its central angle from
$P_{\rm u}$ does not exceed $\phiu$. Therefore,
$P_i(u,v)\in\mathcal C(P_{\rm u},\phiu)$ only if
$\cos\tau_i(u,v)\ge\cos\phiu$. Solving \eqref{eq:psi12} for the along-track
coordinate gives
\begin{equation}
\cos v\ge\Lambda_i(u),
\label{eq:cosx_condition}
\end{equation}
where
\begin{subequations}
\label{eq:Lambda12}
\begin{align}
\Lambda_1(u)
&=\frac{\cos\phiu-\sin u\sin\delta}
        {\cos u\cos\delta},
\label{eq:Lambda1}\\
\Lambda_2(u)
&=\frac{\cos\phiu+\sin u\sin\delta}
        {\cos u\cos\delta}.
\label{eq:Lambda2}
\end{align}
\end{subequations}
Under the visibility condition in \eqref{eq:visibility}, the relevant angles remain in the minor-cap
regime and $\cos u\cos\delta>0$. Whenever $|\Lambda_i(u)|\le1$,
\eqref{eq:cosx_condition} is therefore equivalent to
\begin{equation}
|v|\le\alpha_i(u),\qquad
\alpha_i(u)=\cos^{-1}\!\Lambda_i(u),\quad i=1,2.
\label{eq:alpha12}
\end{equation}
Thus, for a given cross-track distance $u$, $\alpha_i(u)$ specifies the 
maximum magnitude of the along-track coordinate $v$ for which 
 $P_i(u,v)$ remains inside the coverage cap. 
The ranges of these coordinates follow from
$\Lambda_i(u)\le1$. Specifically,
\begin{subequations}
\label{eq:upperbound}
\begin{align}
\Lambda_1(u)\le1
&\Longleftrightarrow |u-\delta|\le\phiu,
\label{eq:upperbound1}\\
\Lambda_2(u)\le1
&\Longleftrightarrow u+\delta\le\phiu.
\label{eq:upperbound2}
\end{align}
\end{subequations}
We are now in a position to derive the joint distribution of the UE track-aligned coordinates $u$ and $v$, as established in the following lemma. 
\begin{lemma}
\label{lem:UV}
Let $u$ and $v$ be the cross-track and along-track coordinates, defined by \eqref{eq:uv_def}, of a random UE on a coverage cap $\mathcal{C}(P_u, \phi_u)$. Then the joint PDF of  $u$ and $v$ is expressed as follows. If $0\le\delta<\phiu$, then
\begin{equation}
\!\!\!\!\!\pdf{u,v}(u,v)=
\begin{cases}
\dfrac{\cos u}{\pi(1-\cos\phiu)},
&\begin{aligned}
&0\le u\le\phiu-\delta,\\[-1mm]
&|v|\le\alpha_2(u),
\end{aligned}\\[4mm]
\dfrac{\cos u}{2\pi(1-\cos\phiu)},
&\begin{aligned}
&0\le u\le\phiu-\delta,\\[-1mm]
&\alpha_2(u)<|v|\le\alpha_1(u),
\end{aligned}\\[4mm]
\dfrac{\cos u}{2\pi(1-\cos\phiu)},
&\begin{aligned}
&\phiu-\delta<u\le\phiu+\delta,\\[-1mm]
&|v|\le\alpha_1(u),
\end{aligned}\\[4mm]
0,&\rm{otherwise}.
\end{cases}
\label{eq:fUV_cross}
\end{equation}
If $\delta\ge\phiu$, then
\begin{equation}
\pdf{u,v}(u,v)=
\begin{cases}
\dfrac{\cos u}{2\pi(1-\cos\phiu)},
&\begin{aligned}
&\delta-\phiu\le u\le\delta+\phiu,\\[-1mm]
&|v|\le\alpha_1(u),
\end{aligned}\\[4mm]
0,&\rm{otherwise}.
\end{cases}
\label{eq:fUV_nocross}
\end{equation}
\end{lemma}
\textit{Proof:} See Appendix \ref{proofLema2}.

\begin{corollary}
\label{cor:UV_center}
If the ground track passes through the coverage cell center, i.e., $\delta=0$, then
$\alpha_1(u)=\alpha_2(u)=\alpha(u)$, where
\begin{equation}
\alpha(u)
=
\cos^{-1}\!\left(\frac{\cos\phiu}{\cos u}\right),
\qquad 0\le u\le\phiu.
\label{eq:alpha_center}
\end{equation}
The joint PDF reduces to
\begin{equation}
\pdf{u,v}(u,v)
=
\frac{\cos u}{\pi(1-\cos\phiu)},
\;
0\le u\le\phiu,\; |v|\le\alpha(u),
\label{eq:fUV_center}
\end{equation}
\end{corollary}
\begin{proof}
For the case when the ground track passes through the cap center, $\delta=0$. 
Therefore, from \eqref{eq:alpha12},
$\alpha_1(u)
=
\alpha_2(u)
=
\cos^{-1}\!\left(\frac{\cos\phiu}{\cos u}\right)
= \alpha(u).$ 
Moreover, setting $\delta=0$ in \eqref{eq:upperbound} shows that both
branches intersect the coverage cap if 
$0\le u\le\phiu.$ 
For every $u$ in this interval, the along-track coordinates
satisfy $|v|\le\alpha(u)$. 
Since $\delta=0<\phiu$, the first case of Lemma~\ref{lem:UV} applies.
Because $\alpha_1(u)=\alpha_2(u)$, this  provides $ 0\le u\le\phiu,\; |v|\le\alpha(u),$ and 
both  $P_1(u,v)$ and $P_2(u,v)$ contribute to the
distribution density. By using  the contribution of each as 
$g(u)=
\frac{\cos u}{2\pi(1-\cos\phiu)}$, 
we get \eqref{eq:fUV_center}.
\end{proof}

\section{Residual Doppler-induced C/I Analysis}
\label{sec:ci}
\subsection{Distribution of C/I over the Coverage Cell}
In this section, we characterize the C/I performance under the residual Doppler effect.  From \eqref{eq:ank} -- \eqref{eq:rx} and  for a  Doppler scaling $\eta$, the instantaneous C/I at the $n$th subcarrier is
\begin{equation}
\Gamma_{n|\eta}=\frac{a_{n,n}(\eta)\,g_{n}}{\sum_{k\in\setN,\,k\neq n}a_{n,k}(\eta)\,g_{k}}, 
\label{eq:ci}
\end{equation}
 where $a_{n,k}(\eta)$ and $a_{n,n}(\eta)$ are given in \eqref{eq:ank} and \eqref{eq:ann}, respectively. Since no power control is considered in this work, the  factor $P_{\rm s}\beta$ in \eqref{eq:rx}   is the same for all subcarriers, and hence it is cancelled in \eqref{eq:ci}. In the following lemma, we  compute the conditional CDF of the C/I for a given Doppler scaling. 

\begin{lemma}
\label{cor:approx}
For integer $m$, and for a given Doppler scaling $\eta$, the conditional CDF of $\Gamma_n$ is approximated  as
\begin{equation}
\cdf{\Gamma_{n}|\eta}(\gamma)\approx\sum_{r=0}^{m}\binom{m}{r}(-1)^{r}
\prod_{\substack{k\in\setN\\k\neq n}}\left(1+\frac{r\chi\gamma}{m}\,\frac{a_{n,k}(\eta)}{a_{n,n}(\eta)}\right)^{-m},
\label{eq:cor_approx}
\end{equation}
\end{lemma}
where $\chi= m\,(m!)^{-1/m}$
\begin{proof}
Using the C/I expression given in \eqref{eq:ci}, the CDF of $\Gamma_n (\eta)$ can be expressed as
\begin{eqnarray}
  \cdf{\Gamma_{n}|\eta}(\gamma)&=&\text{P}_r[\Gamma_{n|\eta}\leq\gamma] \nonumber\\
  &&\!\!\!\!\!\!\!\!\!\!\!=\text{P}_r\left[\frac{a_{n,n}(\eta)\,g_{n}}{\sum_{k\in\setN,\,k\neq n}a_{n,k}(\eta)\,g_{k}}\leq\gamma\right] 
  \nonumber\\
  &&\!\!\!\!\!\!\!\!\!\!\!=\text{P}_r\left[g_n\leq\frac{\gamma I_n (\eta)}{a_{n,n}(\eta)}\right],
  \label{Fc3}
\end{eqnarray}
where $I_n(\eta)=\sum_{k\in\setN,\,k\neq n}a_{n,k}(\eta)\,g_{k}$ is the ICI at the $n$th subcarrier due to residual Doppler. Then applying Alzer's lemma \cite{alzer1997some,andrews2016modeling}, we can express \eqref{Fc3}  as 
\begin{eqnarray}    
\cdf{\Gamma_{n}|\eta}(\gamma)&\approx&\sum_{r=0}^{m}\binom{m}{r}(-1)^{r} \E_{I_{n}}\left[\exp{\left(-\frac{r\gamma\chi I_n (\eta)}{a_{n,n}(\eta)}\right)}\right]
\nonumber\\
&&\!\!\!\!\!\!\!\!\!\!=\sum_{r=0}^{m}\binom{m}{r}(-1)^{r} \mathcal{L}_{I_{n}(\eta)}\left ( \frac{r\gamma \chi}{a_{n,n}(\eta)}\right),
\label{Fc4}
\end{eqnarray}
where $\mathcal{L}_{I_{n}(\eta)}(s)$ is the Laplace transform of the ICI at the  $n$th subcarrier for a given $\eta$. Assuming independent small-scale fading across subcarriers, $\mathcal{L}_{I_{n}(\eta)}(s)$ is given by
\begin{eqnarray}
\mathcal{L}_{I_{n}(\eta)}(s)&=&\E_{g_{k}}\left[\exp{\left(-s \sum_{k\in\setN,\,k\neq n}a_{n,k}(\eta)\,g_{k}\right)}\right]\nonumber \\
&&\!\!\!\!\!\!\!\!\!\!\!\!=\prod_{\substack{k\in\setN\\k\neq n}}\E_{g_{k}}\bigg[\exp{\Big(-s a_{n,k}(\eta)\,g_{k}\Big)}\bigg]\nonumber\\
&&\!\!\!\!\!\!\!\!\!\!\!\!=\prod_{\substack{k\in\setN\\k\neq n}}\Big(1+\frac{1}{m}\,s\,a_{n,k}(\eta)\Big)^{-m}.
\label{eq:laplace}
\end{eqnarray}
Then, substituting \eqref{eq:laplace} in \eqref{Fc4} gives the results in \eqref{eq:cor_approx}.
\end{proof}
\begin{corollary}
\label{cor:rayleigh}
For $m=1$ which corresponds to Rayleigh fading channel, \eqref{eq:cor_approx}  gives the exact result such that
\begin{equation}
\cdf{\Gamma_{n}|\eta}(\gamma)=1-\prod_{\substack{k\in\setN\\k\neq n}}\left(1+\gamma\,\frac{a_{n,k}(\eta)}{a_{n,n}(\eta)}\right)^{-1}.
\label{eq:rayleigh}
\end{equation}
\end{corollary}

Building on these results, we now derive the final CDF of the C/I, averaged over the spatial distribution of the UEs within the coverage cell, as stated in the following theorem.

\begin{theorem}
\label{thm1:uncond}
Consider a wideband OFDM-based LEO satellite downlink in which the ground UEs
are uniformly distributed over the spherical coverage cap. Then, under the
residual Doppler effect, the CDF of the C/I at the $n\rm th$  subcarrier is given
by \eqref{eq:CDF_CI_cross} for $0\le\delta<\phiu$ and by
\eqref{eq:CDF_CI_nocross} for $\delta\ge\phiu$, both shown at the top of the
next page,
\begin{figure*}
\begin{align}
\cdf{\Gamma_n}(\gamma)
&=
\frac{1}{2\pi(1-\cos\phiu)}
\sum_{r=0}^{m}\binom{m}{r}(-1)^r
\Bigg[
\int_{0}^{\phiu-\delta}
\cos u
\Bigg(
\int_{-\alpha_1(u)}^{\alpha_1(u)}
\mathcal{M}_{n,r}(u,v;\gamma,v_{\rm sat})\,dv
\nonumber\\
&\hspace{30mm}
+
\int_{-\alpha_2(u)}^{\alpha_2(u)}
\mathcal{M}_{n,r}(u,v;\gamma,v_{\rm sat})\,dv
\Bigg)du 
+
\int_{\phiu-\delta}^{\phiu+\delta}
\cos u
\int_{-\alpha_1(u)}^{\alpha_1(u)}
\mathcal{M}_{n,r}(u,v;\gamma,v_{\rm sat})\,dv\,du
\Bigg].
\label{eq:CDF_CI_cross}
\end{align}
\hrule
\vspace{-0.2cm}
\end{figure*}
\begin{figure*}
\begin{align}
\cdf{\Gamma_n}(\gamma)
&=
\frac{1}{2\pi(1-\cos\phiu)}
\sum_{r=0}^{m}\binom{m}{r}(-1)^r
\int_{\delta-\phiu}^{\delta+\phiu}
\cos u
\int_{-\alpha_1(u)}^{\alpha_1(u)}
\mathcal{M}_{n,r}(u,v;\gamma,v_{\rm sat})
\,dv\,du .
\label{eq:CDF_CI_nocross}
\end{align}
\hrule
\vspace{-0.2cm}
\end{figure*}
where $\mathcal{M}_{n,r}(u,v;\gamma,v_{\rm sat})$ is given as
\begin{eqnarray}
\mathcal{M}_{n,r}(u,v;\gamma,v_{\rm sat})
&\!\!\!\!\!=&\!\!\!\!\!\!
\prod_{\substack{k\in\setN\\k\neq n}}
\Bigg(
1+\frac{r\chi\gamma}{m}
\frac{\sin^{2}(\pi \zeta(u,v;v_{\rm sat}) n/N)}
     {\sin^{2}\!\big(\pi\zeta(u,v;v_{\rm sat})n\big)}\nonumber\\
     \nonumber\\&&\!\!\!\!\!\!\!\!\!\times
\frac{\sin^{2}\!\big(\pi\zeta(u,v;v_{\rm sat})k\big)}
     {\sin^{2}\!\left(\frac{\pi}{N}[k-n]\right)}
\Bigg)^{-m}.
\label{eq:G_n_r}
\end{eqnarray}
\end{theorem}

\begin{proof}
 We first redefine the C/I in \eqref{eq:ci} taking into account the track-aligned coordinates. Since  $|\eta|\ll 1$ in practical LEO systems, 
 the C/I depends
on $\eta$ only through its magnitude. Hence, using
$\zeta=|\eta|$ as defined in Section \ref{sec:doppler}, the C/I at the $n$th
subcarrier for a UE located at  $u$ and $v$,  can be defined  as
\begin{eqnarray}   
\Gamma_{n}(u,v;v_{\rm sat})
&=&\nonumber\\
&&\!\!\!\!\!\!\!\!\!\!\!\!\!\!\!\!\!\!\!\!\!\!\!\!\!\!\!\!\!\!\!\!\!\!\!\!\!\!\!\!\!\!\!\!\!\!\!\!\!\!\!\frac{
\displaystyle
\sin^{2}(\pi n\zeta(u,v;v_{\rm sat}))
\,g_{n}
}{ \sin^{2}(\pi n\zeta (u,v;v_{\rm sat})/N)
\displaystyle
\sum_{\substack{k\in\setN\\k\neq n}}
\frac{\sin^{2}(\pi k \zeta (u,v;v_{\rm sat}))}
{\sin^{2}\!\big(\tfrac{\pi}{N}[k-n]\big)}\,g_{k}
}.
\label{eq:ciZeta}
\end{eqnarray}
Applying Lemma \ref{cor:approx} for the C/I expression in \eqref{eq:ciZeta},
 the C/I CDF at the $n$th subcarrier can be expressed as in \eqref{eq:thm_uncond2} at the top of the next page. 
\begin{figure*} [!t]
\begin{eqnarray}
\cdf{\Gamma_{n}}(\gamma)= \sum_{r=0}^{m}\binom{m}{r}(-1)^{r}
\mathbb{E}_{u,v}\Bigg\{\prod_{\substack{k\in\setN\\k\neq n}}\left(1+\frac{r\chi\gamma}{m}\,\frac{\sin^{2}(\pi \zeta(u,v;v_{\rm sat}) n/N)}{\sin^{2}(\pi \zeta(u,v;v_{\rm sat}) n)}\frac{\sin^{2}(\pi \zeta(u,v;v_{\rm sat}) k)}{\sin^{2}\!\big(\tfrac{\pi}{N}[k-n]\big)}\right)^{-m}\Bigg\},
\label{eq:thm_uncond2}
\end{eqnarray}
\hrule
\vspace{-0.2cm}
\end{figure*}
Let $\mathcal{M}_{n,r}(u,v;\gamma,v_{\rm sat})$ is defined as in \eqref{eq:G_n_r}, then the CDF expressions in \eqref{eq:CDF_CI_cross} and \eqref{eq:CDF_CI_nocross} are obtained by averaging \eqref{eq:thm_uncond2} over $u$ and $v$ using the joint PDFs in \eqref{eq:fUV_cross} and \eqref{eq:fUV_nocross}, respectively.
\end{proof}
Although Theorem~\ref{thm1:uncond} provides an exact 
representation of the C/I CDF, obtaining closed-form
expressions for the nested integrals in
\eqref{eq:CDF_CI_cross} and \eqref{eq:CDF_CI_nocross}
is analytically intractable due to the nonlinear dependence of the integrands on the UE location and the product over interfering subcarriers. 
Moreover, direct numerical
integration can be computationally demanding, particularly
when evaluating the CDF over multiple subcarriers and system configurations. To address this
challenge, we employ two-dimensional Gauss--Legendre (GL)
quadrature to approximate the nested integrals by finite
weighted sums \cite{zwillinger2002crc,zia2022effects,wang2026beamforming}. The resulting tractable approximation is
established in the following theorem.

\begin{theorem}
\label{thm:uncond_GL}
For the system considered in Theorem~\ref{thm1:uncond}, the CDF of the C/I at the
$n\rm th$ subcarrier can be approximated using two-dimensional GL
quadrature as in \eqref{eq:CDF_CI_cross_GL} for $0\le\delta<\phiu$ and in
\eqref{eq:CDF_CI_nocross_GL} for $\delta\geq\phiu$ at the top of the next page,
\begin{figure*}
\begin{align}
\cdf{\Gamma_n}(\gamma)
&\approx
\frac{1}{2\pi(1-\cos\phiu)}
\sum_{r=0}^{m}\binom{m}{r}(-1)^r
\sum_{i=1}^{L_u} w_i
\Bigg[
\frac{\phiu-\delta}{2}\cos u_i^{(1)}
\sum_{j=1}^{L_v}\tilde{w}_j
\Big(
\alpha_1\big(u_i^{(1)}\big)\,
\mathcal{M}_{n,r}\big(u_i^{(1)},\alpha_1(u_i^{(1)})\tilde{t}_j;\gamma,v_{\rm sat}\big)
\nonumber\\
&\hspace{5mm}
+
\alpha_2\big(u_i^{(1)}\big)\,
\mathcal{M}_{n,r}\big(u_i^{(1)},\alpha_2(u_i^{(1)})\tilde{t}_j;\gamma,v_{\rm sat}\big)
\Big)
+
\delta\cos u_i^{(2)}\,\alpha_1\big(u_i^{(2)}\big)
\sum_{j=1}^{L_v}\tilde{w}_j\,
\mathcal{M}_{n,r}\big(u_i^{(2)},\alpha_1(u_i^{(2)})\tilde{t}_j;\gamma,v_{\rm sat}\big)
\Bigg],
\label{eq:CDF_CI_cross_GL}
\end{align}
\hrule
\end{figure*}
\begin{figure*}
\begin{align}
\cdf{\Gamma_n}(\gamma)
&\approx
\frac{\phiu}{2\pi(1-\cos\phiu)}
\sum_{r=0}^{m}\binom{m}{r}(-1)^r
\sum_{i=1}^{L_u} w_i\cos u_i^{(3)}\,\alpha_1\big(u_i^{(3)}\big)
\sum_{j=1}^{L_v}\tilde{w}_j\,
\mathcal{M}_{n,r}\big(u_i^{(3)},\alpha_1(u_i^{(3)})\tilde{t}_j;\gamma,v_{\rm sat}\big).
\label{eq:CDF_CI_nocross_GL}
\end{align}
\hrule
\vspace{-0.2cm}
\end{figure*}
where $\{t_i,w_i\}_{i=1}^{L_u}$ and $\{\tilde{t}_j,\tilde{w}_j\}_{j=1}^{L_v}$ are the
$L_u$- and $L_v$-point GL nodes and weights on $[-1,1]$, i.e., $t_i$ is the $i\rm th$ 
root of the Legendre polynomial $P_{L_u}(t)$ and
$w_i=2/\big[(1-t_i^2)\big(P'_{L_u}(t_i)\big)^2\big]$, similarly for $\tilde{t}_j$ and
$\tilde{w}_j$ with $L_v$, $\mathcal{M}_{n,r}(\cdot)$ is given in \eqref{eq:G_n_r},
and the mapped angular nodes are
\begin{equation}
u_i^{(1)}=\frac{\phiu-\delta}{2}\,(1+t_i),\quad
u_i^{(2)}=\delta\,t_i+\phiu,\quad
u_i^{(3)}=\phiu\,t_i+\delta .
\label{eq:GL_nodes}
\end{equation}
The approximations in \eqref{eq:CDF_CI_cross_GL} and \eqref{eq:CDF_CI_nocross_GL}
converge to the exact expressions in \eqref{eq:CDF_CI_cross} and
\eqref{eq:CDF_CI_nocross} as $L_u,L_v\to\infty$.
\end{theorem}

\textit{Proof:} see Appendix \ref{proofTheorem2}

\begin{corollary}
\label{cor:CI_center}
If the ground track passes through the coverage-cap center, i.e., $\delta=0$, then
$\alpha_1(u)=\alpha_2(u)=\alpha(u)$, and the CDF of the C/I at subcarrier $n$
reduces to \eqref{eq:CDF_CI_center} at the top of the next page, which can be
approximated using GL quadrature as in \eqref{eq:CDF_CI_center_GL},
\begin{figure*}
\begin{align}
\cdf{\Gamma_n}(\gamma)
&=
\frac{1}{\pi(1-\cos\phiu)}
\sum_{r=0}^{m}\binom{m}{r}(-1)^r
\int_{0}^{\phiu}
\cos u
\int_{-\alpha(u)}^{\alpha(u)}
\mathcal{M}_{n,r}(u,v;\gamma,v_{\rm sat})
\,dv\,du
\label{eq:CDF_CI_center}\\
\cdf{\Gamma_n}(\gamma)&\approx
\frac{\phiu}{2\pi(1-\cos\phiu)}
\sum_{r=0}^{m}\binom{m}{r}(-1)^r
\sum_{i=1}^{L_u} w_i\cos \bar{u}_i\,\alpha(\bar{u}_i)
\sum_{j=1}^{L_v}\tilde{w}_j\,
\mathcal{M}_{n,r}\big(\bar{u}_i,\alpha(\bar{u}_i)\tilde{t}_j;\gamma,v_{\rm sat}\big),
\label{eq:CDF_CI_center_GL}
\end{align}
\hrule
\vspace{-0.1cm}
\end{figure*}
where $\alpha(u)=
\cos^{-1}\!\left(\frac{\cos\phiu}{\cos u}\right)$ and $\bar{u}_i=\frac{\phiu}{2}\,(1+t_i)$ with $\{t_i,w_i\}_{i=1}^{L_u}$ and $\{\tilde{t}_j,\tilde{w}_j\}_{j=1}^{L_v}$ are the
GL nodes and weights defined in Theorem~\ref{thm:uncond_GL}.
\end{corollary}
\begin{proof}
Averaging \eqref{eq:thm_uncond2} over $u$ and $v$ using the joint PDF in
\eqref{eq:fUV_center} gives \eqref{eq:CDF_CI_center}. Next, following the steps in the  proof of Theorem~\ref{thm:uncond_GL} to \eqref{eq:CDF_CI_center} with $(a,b)=(0,\phiu)$ yields the nodes $\bar{u}_i$  and
the derivative $d\bar{u}_i/dt_i=\frac{\phiu}{2}$, which gives \eqref{eq:CDF_CI_center_GL}.
\end{proof}
\vspace{-0.4cm}
\subsection{Maximum-Doppler UE Performance Analysis}
In this section, we investigate the performance of the worst-case UE in terms of Doppler shift, which corresponds to the UE experiencing the maximum Doppler magnitude within the coverage cell. First we characterize the maximum Doppler scaling magnitude $\zeta_{\text{max}}$ as obtained by the following proposition.  
 
\begin{proposition}
\label{prop:worst_UE}
Let \eqref{eq:visibility} hold, and let $\zeta_{\max}$ denotes the maximum of
$\zeta(u,v;v_{\rm sat})$ over the coverage cell. Then $\zeta_{\max}$ can be obtained as follows
\begin{align}
\zeta_{\max}
&=\max_{\substack{\max(0,\delta-\phiu)\le u\le\delta+\phiu\\ |v|\le\alpha_1(u)}}
\zeta(u,v;v_{\rm sat}) \nonumber\\
&\!\!\!\!\!\!\!\!\!=\max_{\max(0,\delta-\phiu)\le u\le\delta+\phiu}
\zeta\big(u,-\operatorname{sgn}(v_{\rm sat})\,\alpha_1(u);v_{\rm sat}\big),
\label{eq:worst_reduction}
\end{align}
Let $u^\star$  and $v^\star=-\operatorname{sgn}(v_{\rm sat})\,\alpha_1(u^\star)$ be the coordinates that maximize 
\eqref{eq:worst_reduction}.
As such
\begin{enumerate}
\item If $\delta=0$, then $u^\star=0$, $v^\star=-\operatorname{sgn}(v_{\rm sat})\,\phiu$, and
\begin{equation}
\zeta_{\max}=
\frac{\varrho\sin(\phiu+|v_{\rm sat}|)}
{\sqrt{1+q^2-2q\cos(\phiu+|v_{\rm sat}|)}}.
\label{eq:zeta_max_center}
\end{equation}
\item If $\delta>0$, then $u^\star>0$, i.e., the maximum-Doppler UE lies strictly off
the ground track, on the same side as the cell center.
\item If $v_{\rm sat}=0$ and $\delta>0$, then  
\begin{align}
u^\star&=\sin^{-1}\!\Big(\sin\delta\cos\phiu \nonumber\\
&\qquad-\sin\phiu\cos\delta\,\big(\kappa-\sqrt{\kappa^2-1}\big)\Big),
\label{eq:ustar_closed}
\end{align}
with $v^\star=\pm\alpha_1(u^\star)$, where
\begin{equation}
\kappa=\frac{1+q^2-2q\cos\phiu\cos\delta}{2q\sin\phiu\sin\delta}>1.
\label{eq:kappa}
\end{equation}
This gives 
\begin{align}
\zeta_{\max}&=\varrho\sqrt{\frac{\sin\phiu\,\big(\kappa-\sqrt{\kappa^2-1}\big)}{q\sin\delta}},
\label{eq:zeta_max_closed}
\end{align}
\end{enumerate}
In all cases, by \eqref{eq:residual_mag}, the maximum residual Doppler at the $n\rm th$ subcarrier is
$|n|\Delta f\,\zeta_{\max}$ for every $n\neq0$.
\end{proposition}
\textit{Proof:} see Appendix \ref{poofPropostion1}

\begin{theorem}
\label{thm:CDF_worst}
For a UE located at  $(u^\star,v^\star)$, i.e., the UE
that experiences the maximum Doppler scaling magnitude $\zeta_{\max}$, the CDF of the C/I at the $n\rm th$  subcarrier 
is given by
\begin{align}
\cdf{\Gamma_{n}}^{\rm MD}(\gamma)
&\approx\sum_{r=0}^{m}\binom{m}{r}(-1)^{r}
\prod_{\substack{k\in\setN\\k\neq n}}
\left(1+\frac{r\chi\gamma\pi^{2}\zeta_{\max}^{2}\,k^{2}}
{m N^{2}\sin^{2}\!\big(\tfrac{\pi}{N}[k-n]\big)}\right)^{-m}.
\label{eq:CDF_worst_approx}
\end{align}
\end{theorem}

\begin{proof}
For the
 UE with maximum Doppler, the location is deterministic and equal to $(u^\star,v^\star)$. Considering this and  by
Proposition~\ref{prop:worst_UE},
$\zeta(u^\star,v^\star;v_{\rm sat})=\zeta_{\max}$. Substituting into
\eqref{eq:thm_uncond2} yields
\begin{align}
\cdf{\Gamma_{n}}^{\rm MD}(\gamma)
&=\sum_{r=0}^{m}\binom{m}{r}(-1)^{r}
\prod_{\substack{k\in\setN\\k\neq n}}
\bigg(1+\frac{r\chi\gamma}{m} \nonumber\\
&\quad\times\frac{\sin^{2}(\pi\zeta_{\max}n/N)}{\sin^{2}(\pi\zeta_{\max}n)}\,
\frac{\sin^{2}(\pi\zeta_{\max}k)}{\sin^{2}\!\big(\tfrac{\pi}{N}[k-n]\big)}\bigg)^{-m}
\label{eq:CDF_worst}
\end{align}

Next, since
$\zeta_{\max}\ll1$, the arguments $\pi\zeta_{\max}n/N$,
$\pi\zeta_{\max}n$, and $\pi\zeta_{\max}k$ are small for all $k,n\in\setN$. Hence,
$\sin^{2}(\pi\zeta_{\max}n/N)/\sin^{2}(\pi\zeta_{\max}n)\approx1/N^{2}$ and
$\sin^{2}(\pi\zeta_{\max}k)\approx\pi^{2}\zeta_{\max}^{2}k^{2}$, which yields
\eqref{eq:CDF_worst_approx}.
\end{proof}

When $\delta=0$ or $v_{\rm sat}=0$, $\zeta_{\max}$ is available in closed form,
which leads to the following explicit expressions.

\begin{corollary}
\label{cor:CDF_worst_center}
If $\delta=0$, the CDF of the C/I at the $n\rm th$  subcarrier for the UE with maximum Doppler scaling magnitude $\zeta_{\max}$ is given as  
\begin{align}
\cdf{\Gamma_{n}}^{\rm MD}(\gamma)
&\approx\sum_{r=0}^{m}\binom{m}{r}(-1)^{r}
\prod_{\substack{k\in\setN\\k\neq n}}
\bigg(1+\frac{r\chi\gamma\pi^{2}\varrho^{2}k^{2}}
{mN^{2}\sin^{2}\!\big(\tfrac{\pi}{N}[k-n]\big)} \nonumber\\
&\qquad\times\frac{\sin^{2}(\phiu+|v_{\rm sat}|)}
{1+q^{2}-2q\cos(\phiu+|v_{\rm sat}|)}\bigg)^{-m}.
\label{eq:CDF_worst_center}
\end{align}
\end{corollary}

\begin{proof}
Substituting $\zeta_{\max}$ from \eqref{eq:zeta_max_center} into
\eqref{eq:CDF_worst_approx} yields \eqref{eq:CDF_worst_center}.
\end{proof}

\begin{corollary}
\label{cor:CDF_worst_closest}
If $v_{\rm sat}=0$ and $\delta>0$, the CDF of the C/I at the $n\rm th$  subcarrier for the UE with maximum Doppler scaling magnitude $\zeta_{\max}$ is given as
\begin{align}
\cdf{\Gamma_{n}}^{\rm MD}(\gamma)
&\approx\sum_{r=0}^{m}\binom{m}{r}(-1)^{r}
\prod_{\substack{k\in\setN\\k\neq n}}
\bigg(1+\frac{r\chi\gamma\pi^{2}\varrho^{2}k^{2}}
{mN^{2}\sin^{2}\!\big(\tfrac{\pi}{N}[k-n]\big)} \nonumber\\
&\qquad\times\frac{\sin\phiu\big(\kappa-\sqrt{\kappa^{2}-1}\big)}{q\sin\delta}\bigg)^{-m},
\label{eq:CDF_worst_closest}
\end{align}
where $\kappa$ is given in \eqref{eq:kappa}.
\end{corollary}

\begin{proof}
Substituting $\zeta_{\max}$ from \eqref{eq:zeta_max_closed} into
\eqref{eq:CDF_worst_approx} yields \eqref{eq:CDF_worst_closest}.
\end{proof}

\section{Spectral Efficiency Analysis }
\label{sec:SE_worst}

In this section, we characterize the ergodic SE of the
 UE with the maximum Doppler shift. Unlike the C/I in \eqref{eq:ci}, the signal-to-interference-plus-noise ratio
(SINR) retains the large-scale
attenuation. From \eqref{eq:ank}--\eqref{eq:rx}, and using the fact that $\zeta_{\rm max}=
|\eta_{\rm max}|$, the SINR  at the $n$th subcarrier for the UE with maximum Doppler is
\begin{align}
\Upsilon_{n}^{\rm MD}
&=\frac{P_{\rm s}\beta\,a_{n,n}(\zeta_{\rm max})\,g_{n}}{P_{\rm s}\beta\sum_{k\in\setN,\,k\neq n}a_{n,k}(\zeta_{\rm max})\,g_{k}+\sigma_z^{2}}
\nonumber\\
&=\frac{\xi\,a_{n,n}(\zeta_{\rm max})\,g_{n}}{\xi\sum_{k\in\setN,\,k\neq n}a_{n,k}(\zeta_{\rm max})\,g_{k}+1},
\label{eq:SINR}
\end{align}
where $
\xi=\frac{P_{\rm s}\beta}{\sigma_z^{2}}$ 
is the average received signal-to-noise ratio (SNR) per subcarrier. Then, the ergodic SE at the $n$th
subcarrier is defined as
\begin{equation}
C_{n}^{\rm MD}\triangleq\mathbb{E}\big[\log_{2}(1+\Upsilon_{n}^{\rm MD})\big].
\label{eq:SE_def}
\end{equation}


To obtain an expression for the ergodic SE, we first invoke the following lemma
from \cite{Hamdi2010}.

\begin{lemma}
\label{lem:Hamdi}
Let $X$ and $Y$ be independent nonnegative random variables with Laplace
transforms $\mathcal{L}_{X}(s)=\mathbb{E}[e^{-sX}]$ and
$\mathcal{L}_{Y}(s)=\mathbb{E}[e^{-sY}]$. Then
\begin{equation}
\mathbb{E}_{X,Y}\!\left[\ln\!\left(1+\frac{X}{Y}\right)\right]
=\int_{0}^{\infty}\frac{\mathcal{L}_{Y}(s)-\mathcal{L}_{X}(s)\,\mathcal{L}_{Y}(s)}{s}\,ds.
\label{eq:Hamdi}
\end{equation}
\end{lemma}

\begin{theorem}
\label{thm:SE_worst}
The ergodic SE of the $n\rm th$ 
subcarrier at the maximum-Doppler UE is given by
\begin{align}
C_{n}^{\rm MD}
&\approx\frac{1}{\ln2}\int_{0}^{\infty}
\left[1-\left(1+\frac{s}{m}\right)^{-m}\right]e^{-s/\xi} \nonumber\\
&\quad\times\prod_{\substack{k\in\setN\\k\neq n}}
\left(1+\frac{s\,\pi^{2}\zeta_{\max}^{2}\,k^{2}}
{m N^{2}\sin^{2}\!\big(\tfrac{\pi}{N}[k-n]\big)}\right)^{-m}\frac{ds}{s},
\label{eq:SE_worst}
\end{align}
\end{theorem}

\begin{proof}
Dividing the numerator and denominator of \eqref{eq:SINR} by
$\xi\,a_{n,n}(\zeta_{\max})$ and following the same approximation used in Theorem \ref{thm:CDF_worst}, the SINR  can be
written as
$\Upsilon_{n}^{\rm MD}=X/\big(Y+1/(\xi\,a_{n,n}(\zeta_{\max}))\big)$, where
$X=g_{n}$ and
\begin{align}
Y\approx\sum_{\substack{k\in\setN\\k\neq n}}
\frac{\pi^{2}\zeta_{\max}^{2}\,k^{2}}{N^{2}\sin^{2}\!\big(\tfrac{\pi}{N}[k-n]\big)}\,g_{k}.
\label{eq:Y_ICI}
\end{align}
Since the gains
$g_k$ are independent, $X$ and $Y+1/\xi$ are independent. For
$g_k\sim{\rm Gamma}(m,1/m)$ in \eqref{eq:nakagami},
$\mathcal{L}_{g}(s)=(1+s/m)^{-m}$. As such,   $\mathcal{L}_{X}(s)=(1+s/m)^{-m}$ and
\begin{align}
\mathcal{L}_{Y+1/\xi}(s)=e^{-s/\xi}\prod_{\substack{k\in\setN\\k\neq n}}
\left(1+\frac{s\,\pi^{2}\zeta_{\max}^{2}\,k^{2}}
{m N^{2}\sin^{2}\!\big(\tfrac{\pi}{N}[k-n]\big)}\right)^{-m}.
\label{eq:LY}
\end{align}
Applying Lemma~\ref{lem:Hamdi} with $Y+1/\xi$ in place of $Y$, substituting
$\mathcal{L}_{X}(s)$ and \eqref{eq:LY} into \eqref{eq:Hamdi}, and dividing by
$\ln2$ yields \eqref{eq:SE_worst}.
\end{proof}

\begin{corollary}
\label{cor:SE_center}
If $\delta=0$, the ergodic SE of the $n\rm th$ subcarrier at the maximum-Doppler UE is
\begin{align}
C_{n}^{\rm MD}
&\approx\frac{1}{\ln2}\int_{0}^{\infty}
\left[1-\left(1+\frac{s}{m}\right)^{-m}\right]e^{-s/\xi} \nonumber\\
&\quad\times\prod_{\substack{k\in\setN\\k\neq n}}
\bigg(1+\frac{s\,\pi^{2}\varrho^{2}k^{2}}
{mN^{2}\sin^{2}\!\big(\tfrac{\pi}{N}[k-n]\big)} \nonumber\\
&\qquad\times\frac{\sin^{2}(\phiu+|v_{\rm sat}|)}
{1+q^{2}-2q\cos(\phiu+|v_{\rm sat}|)}\bigg)^{-m}\frac{ds}{s}.
\label{eq:SE_center}
\end{align}
\end{corollary}

\begin{proof}
Substituting $\zeta_{\max}$ from \eqref{eq:zeta_max_center} into
\eqref{eq:SE_worst} yields \eqref{eq:SE_center}.
\end{proof}

\begin{corollary}
\label{cor:SE_closest}
If $v_{\rm sat}=0$ and $\delta>0$, the ergodic SE of the $n\rm th$ subcarrier at the
maximum-Doppler UE is
\begin{align}
C_{n}^{\rm MD}
&\approx\frac{1}{\ln2}\int_{0}^{\infty}
\left[1-\left(1+\frac{s}{m}\right)^{-m}\right]e^{-s/\xi} \nonumber\\
&\quad\times\prod_{\substack{k\in\setN\\k\neq n}}
\bigg(1+\frac{s\,\pi^{2}\varrho^{2}k^{2}}
{mN^{2}\sin^{2}\!\big(\tfrac{\pi}{N}[k-n]\big)} \nonumber\\
&\qquad\times\frac{\sin\phiu\big(\kappa-\sqrt{\kappa^{2}-1}\big)}{q\sin\delta}\bigg)^{-m}\frac{ds}{s},
\label{eq:SE_closest}
\end{align}
where $\kappa$ is given in \eqref{eq:kappa}.
\end{corollary}

\begin{proof}
Substituting $\zeta_{\max}$ from \eqref{eq:zeta_max_closed} into
\eqref{eq:SE_worst} yields \eqref{eq:SE_closest}.
\end{proof}

\begin{remark}
\label{rem:SE_limits}
Two limiting cases of \eqref{eq:SE_worst} clarify the dependence on the SNR.
In the absence of residual Doppler, i.e., $\zeta_{\max}\to0$, the product in
\eqref{eq:SE_worst} equals one, and $C_{n}^{\rm MD}$ reduces to the ergodic
capacity of an interference-free Nakagami-$m$ channel with average SNR
$\xi$, which grows with $\xi$. Conversely, for $\zeta_{\max}\neq 0$, as
$\xi\to\infty$, e.g., by increasing $P_{\rm s}$, $C_{n}^{\rm MD}$ is interference-limited and saturates at 
\begin{align}
C_{n,\infty}^{\rm MD}
&=\frac{1}{\ln2}\int_{0}^{\infty}
\left[1-\left(1+\frac{s}{m}\right)^{-m}\right] \nonumber\\
&\quad\times\prod_{\substack{k\in\setN\\k\neq n}}
\left(1+\frac{s\,\pi^{2}\zeta_{\max}^{2}\,k^{2}}
{m N^{2}\sin^{2}\!\big(\tfrac{\pi}{N}[k-n]\big)}\right)^{-m}\frac{ds}{s},
\label{eq:SE_ceiling}
\end{align}
which is finite for every $n\neq0$ and independent of the transmitted power, 
$P_{\rm s}$. Hence, the residual Doppler imposes an SE
saturation that cannot be overcome by increasing the average received SNR. This saturation effect depends on $\zeta_{\max}$, i.e., on the cell size $\phiu$ and the satellite location
$|v_{\rm sat}|$.
\end{remark}

\section{Numerical Results}
\label{sec:results}

\begin{figure*}[t!]
\centering
\begin{subfigure}[b]{0.33\textwidth}
  \centering
  \includegraphics[width=\textwidth,trim={3mm 0mm 5mm 4mm},clip]{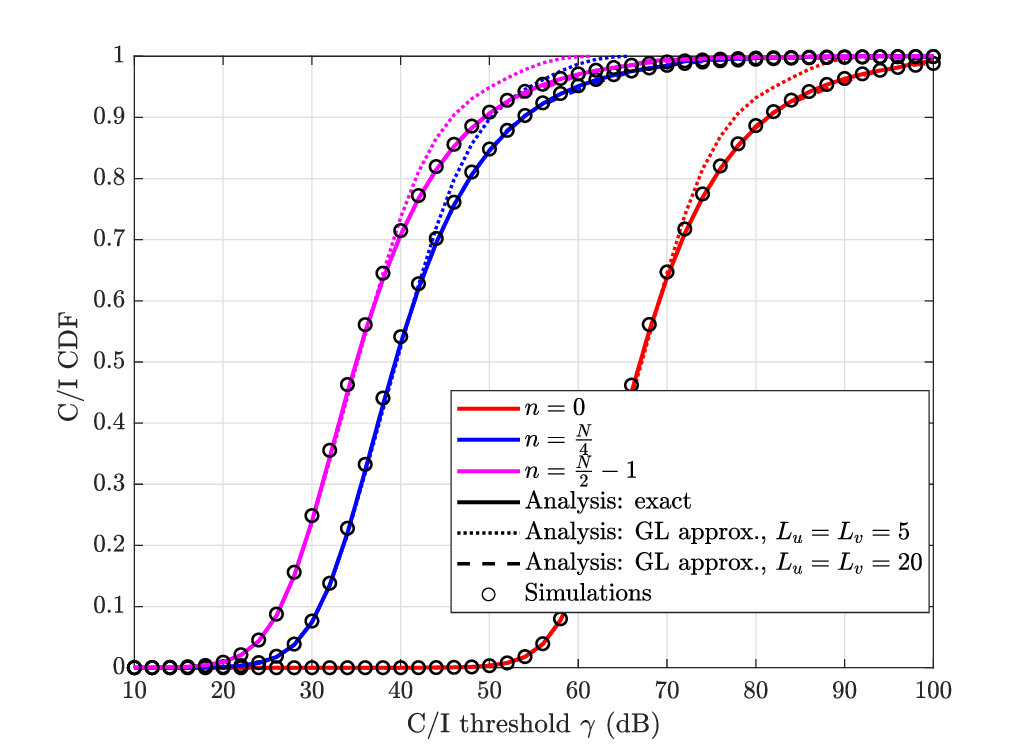}
  \caption{$\delta=1^\circ<\phi_u$}
  \label{fig:ci_cdf_a}
\end{subfigure}%
\hspace{2pt}%
\begin{subfigure}[b]{0.33\textwidth}
  \centering
  \includegraphics[width=\textwidth,trim={3mm 0mm 5mm 4mm},clip]{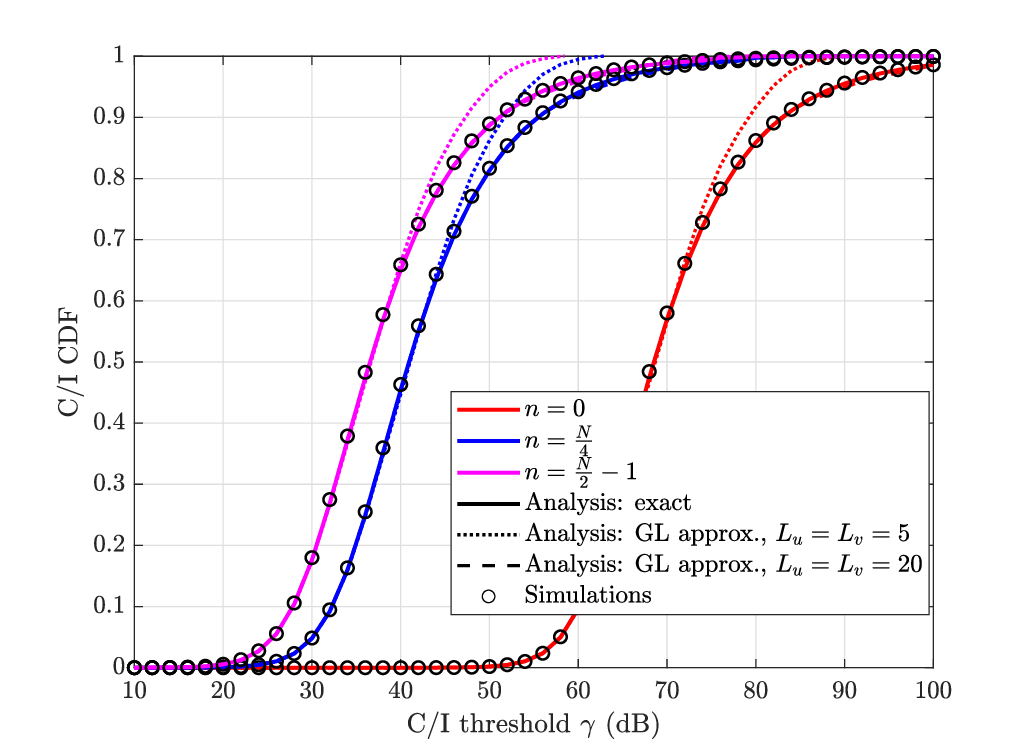}
  \caption{$\delta=4^\circ>\phi_u$}
  \label{fig:ci_cdf_b}
\end{subfigure}%
\hspace{2pt}%
\begin{subfigure}[b]{0.33\textwidth}
  \centering
  \includegraphics[width=\textwidth,trim={3mm 0mm 5mm 4mm},clip]{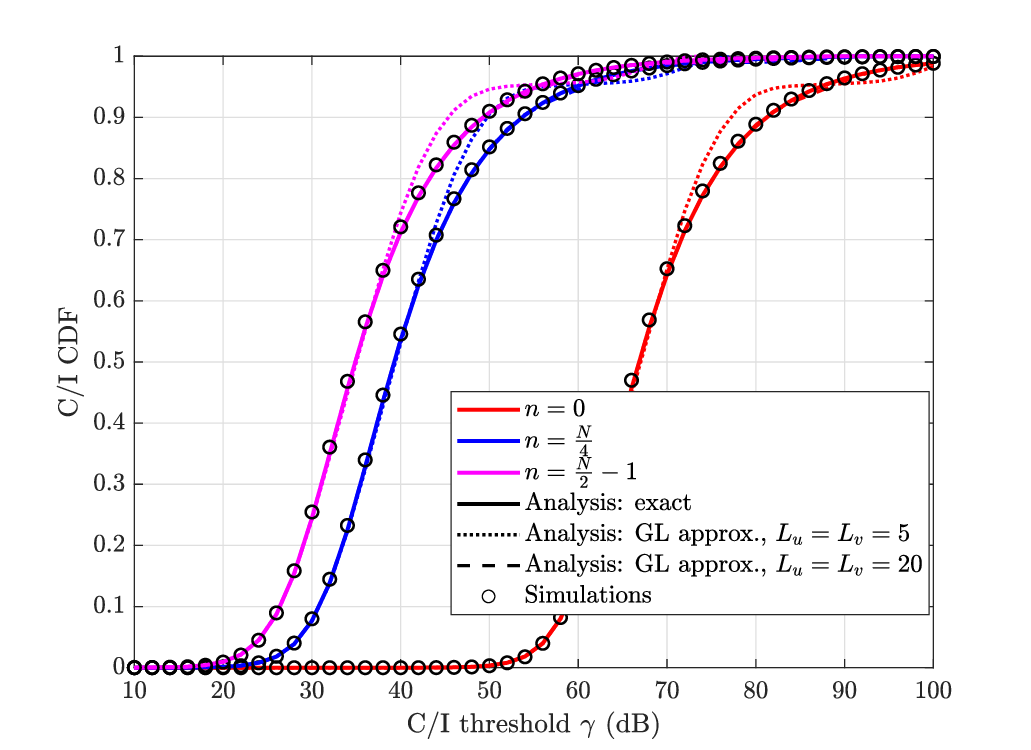}
  \caption{$\delta=0$}
  \label{fig:ci_cdf_c}
\end{subfigure}
\caption{CDF of the C/I for $\phi_u=3^\circ$ and $v_{\rm sat}=1^\circ$, with DFT
size $N=4096$ at a transmission bandwidth $B=1$\,GHz, evaluated at $n=0$,
$n=N/4$, and $n=N/2-1$: (a) the ground track crosses the cell, (b) the ground
track passes far from the cell, and (c) the ground track passes through the
cell center.
\vspace{-0.2cm}
}
\label{fig:ci_cdf_2}
\end{figure*}

This section validates the analysis and quantifies how the residual Doppler
affects the C/I and the SE performance.
Unless stated otherwise, we consider a satellite at altitude $h = 600$~km
above an Earth of radius $\re = 6371$~km, which gives $q = 0.9139$ and a
Doppler scale constant $\varrho = \re\omega_F/c = 2.31\times10^{-5}$. The operating frequency is $f_o=20$ GHz, while the
OFDM signal occupies a bandwidth of $B = 1$~GHz with DFT size $N = 4096$. The Nakagami shape parameter is set to
$m = 2$, and the GL approximations are evaluated with $L_u = L_v \in
\{5, 20\}$ nodes.
The Monte Carlo benchmark is independent of the
analysis, where in each realization the Doppler scaling is obtained from the
three-dimensional locations of the satellite and random UE. The empirical CDF of the C/I and the average SE are formed over
$10^{5}$ realizations.


Fig.~\ref{fig:ci_cdf_2} shows the CDF of the C/I versus the threshold $\gamma$
for three ground-track configurations, at $\phiu=3^\circ$ and
$v_{\rm sat}=1^\circ$. In every subfigure the exact expressions of
Theorem~\ref{thm1:uncond} and Corollary~\ref{cor:CI_center}, namely \eqref{eq:CDF_CI_cross} for
$0\le\delta<\phiu$, \eqref{eq:CDF_CI_nocross} for $\delta\ge\phiu$, and
\eqref{eq:CDF_CI_center} for $\delta=0$, match well with the
simulation over the entire range of $\gamma$ and for all three
subcarriers, which confirms the accuracy of both the joint PDF in 
Lemma~\ref{lem:UV} and the  C/I distribution in Theorem~\ref{thm1:uncond} for all satellite ground-track configurations.
The two GL approximation curves illustrate the convergence asserted in
Theorem~\ref{thm:uncond_GL}. With $L_u=L_v=20$ the approximated results match the exact result.
Fig.~\ref{fig:ci_cdf_2} also shows how the residual Doppler affects the C/I
across the band. At the center subcarrier the Doppler shift is fully
compensated, no residual offset remains, and the median C/I reaches
$66.8$\,dB for $\delta=1^\circ$. Relative to this reference, the residual
Doppler degrades the median C/I by $27.6$\,dB at $n=N/4$ and by $32.0$\,dB at
the edge subcarrier $n=N/2-1$. 
Furthermore, the performance varies with the ground-track location and
improves as $\delta$ increases as shown in the figure. This is because a larger offset
places the  UE at a greater cross-track distance, for which
 the Doppler scaling $\zeta$ is smaller.


\begin{figure}[t]
\centering
\begin{subfigure}[b]{\columnwidth}
  \centering
\includegraphics[width=0.85\columnwidth,trim={3mm 0mm 5mm 4mm},clip]{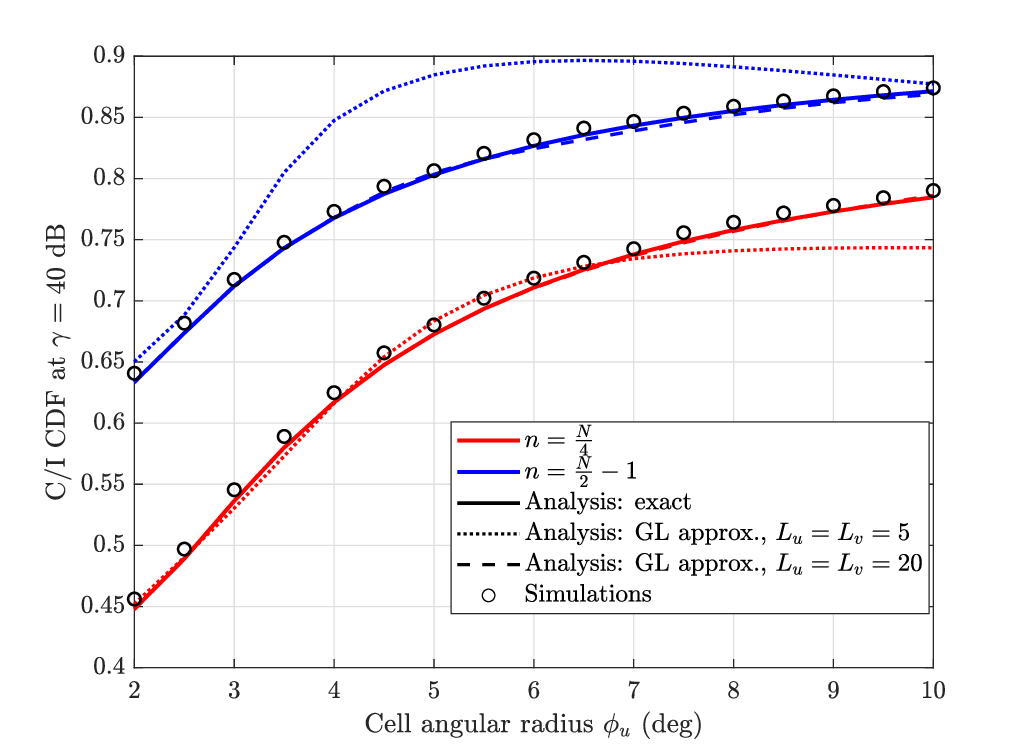}
  \caption{$\delta=0$}
  \label{fig:ci_phiu_a}
\end{subfigure}

\vspace{2pt}

\begin{subfigure}[b]{\columnwidth}
  \centering
  \includegraphics[width=0.85\columnwidth,trim={3mm 0mm 5mm 4mm},clip]{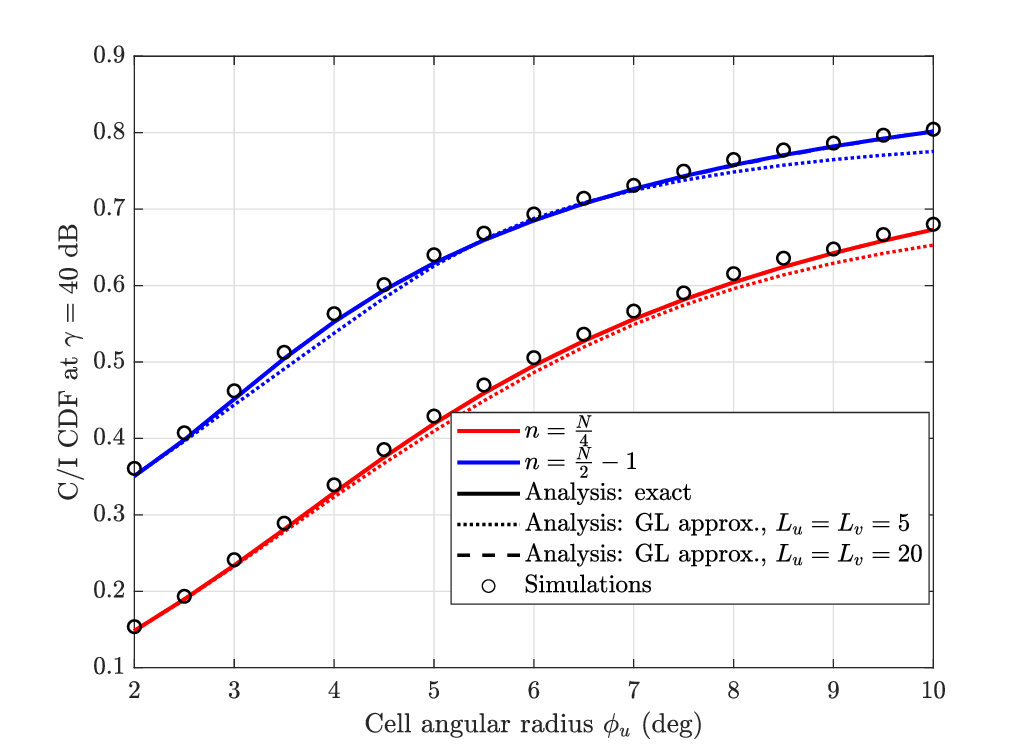}
  \caption{$\delta=10^\circ\ge\phi_u$}
  \label{fig:ci_phiu_b}
\end{subfigure}
\caption{CDF of the C/I at $\gamma=40$\,dB versus the cell angular radius
$\phi_u$, for $v_{\rm sat}=1^\circ$, evaluated at $n=N/4$ and $n=N/2-1$: (a) the ground
track passes through the cell center, and (b) the ground track far from the cell.
\vspace{-0.3cm}
}
\label{fig:ci_cdf_phiu}
\end{figure}

Fig.~\ref{fig:ci_cdf_phiu} plots the CDF of the C/I as a function of the cell angular radius $\phi_u$ at fixed C/I threshold $\gamma=40$\,dB. For
$\delta=0^\circ$ the fraction of UEs below the threshold at $n=N/4$ grows
from $0.45$ at $\phiu=2^\circ$ to $0.79$ at $\phiu=10^\circ$. The $\delta=10^\circ\ge\phiu$ results
behave differently, where at $\phiu=2^\circ$ only $0.15$ of the UEs fall below the
threshold, which increases to $0.68$ at $\phiu=10^\circ$ for $n=N/4$. This figure illustrates that
 when the
cell is small and far from the ground track, the UEs sit at a large
cross-track distance, and the residual Doppler is correspondingly small.  As
$\phiu$ grows, the cell reaches the track, and the advantage disappears. 
Cell
size and distance to ground track  are therefore not interchangeable design parameters, and
the benefit of a large $\delta$ is confined to small $\phi_u$. 
This figure also shows the convergence of the GL 
approximation of Theorem~\ref{thm:uncond_GL} for any value of $\phi_u$ as $L_u$ and $L_v$ are sufficiently large.

\begin{figure}[!t]
\centering
\includegraphics[width=0.9\columnwidth]{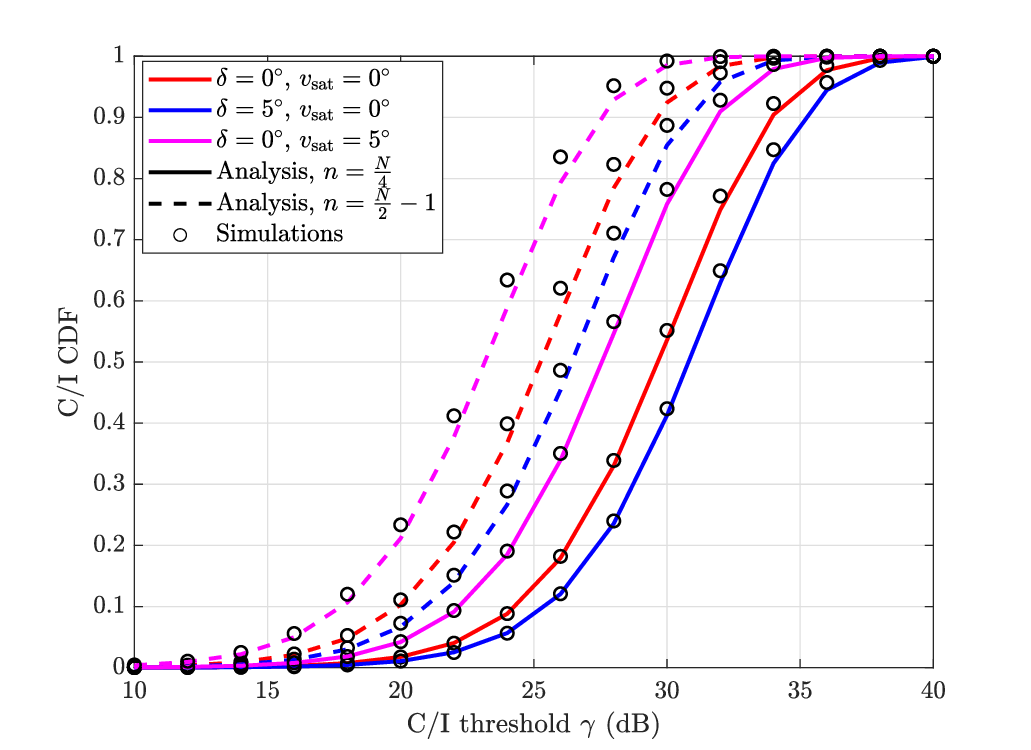}
\caption{CDF of the C/I at the UE with maximum residual Doppler for  $\phi_u=5^\circ$ evaluated at subcarriers $n=N/4$ and $n=N/2-1$ for different satellite track configurations. 
\vspace{-0.5cm}
}
\label{fig:ci_cdf_max}
\end{figure}

The results in Fig.~\ref{fig:ci_cdf_max} demonstrate the C/I distribution of the maximum-Doppler UE for three configurations at
 $\phiu=5^\circ$: $\delta=5^\circ$, $v_{\rm sat}=0$;  $\delta=0$, $v_{\rm sat}=0$; and $\delta=0$, $v_{\rm sat}=5^\circ$. 
The performance under the three
configurations is informative. For example,  displacing the cell center from the ground
track by $\delta=5^\circ$ improves the worst case, whereas advancing the satellite along the
track by  $v_{\rm sat}=5^\circ$ degrades it by more than twice as much, because
the along-track separation affects \eqref{eq:zeta_uv} through
$|\sin(v-v_{\rm sat})|$ while the cross-track coordinate affects it only through
$\cos u$. For $\delta=5^\circ$, $v_{\rm sat}=0$, evaluating
\eqref{eq:ustar_closed} gives $u^\star=3.13^\circ$, so that the
 UE with maximum Doppler lies strictly off the ground track. 
 Furthermore, this figure shows a perfect match between the analytical and simulation results, which illustrates the accuracy of the C/I CDF provided in Theorem \ref{thm:CDF_worst}  calculated based on the  expressions of $\zeta_{\textrm max}$ provided in Proposition \ref{prop:worst_UE}.

\begin{figure}[!t]
\centering
\includegraphics[width=0.9\columnwidth]{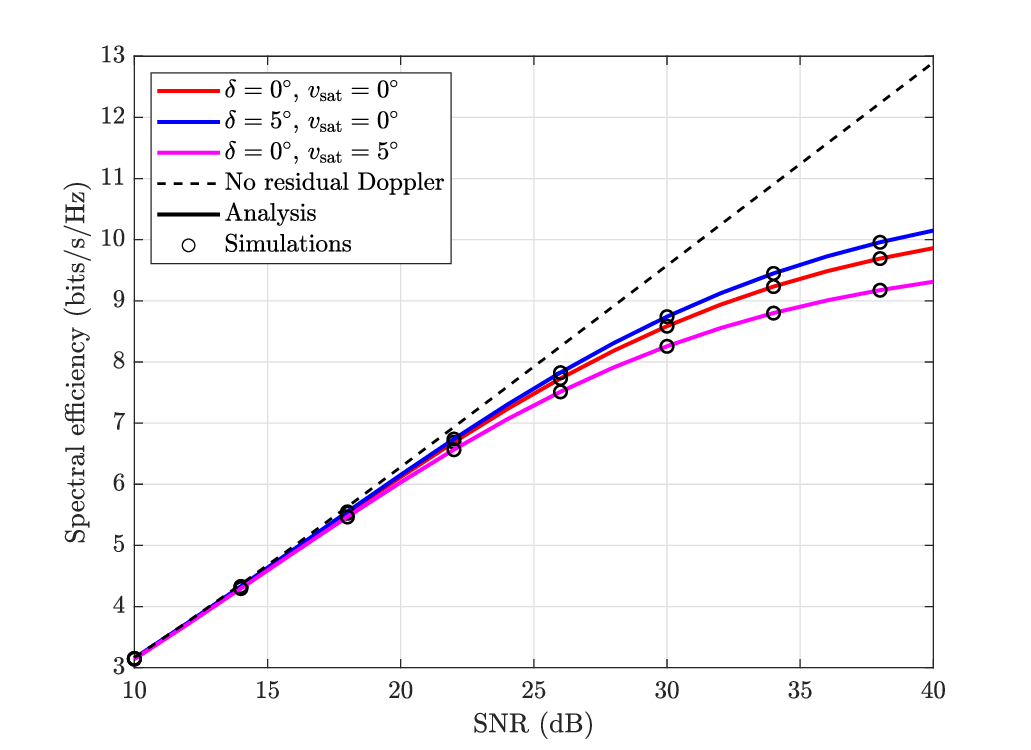}
\caption{Average SE versus the average received SNR at the UE with maximum residual Doppler for $\phi_u=5^\circ$ and different satellite track configurations. 
\vspace{-0.3cm}
}
\label{fig:SE_av}
\end{figure}

\begin{figure}[!t]
\centering
\includegraphics[width=0.9\columnwidth]{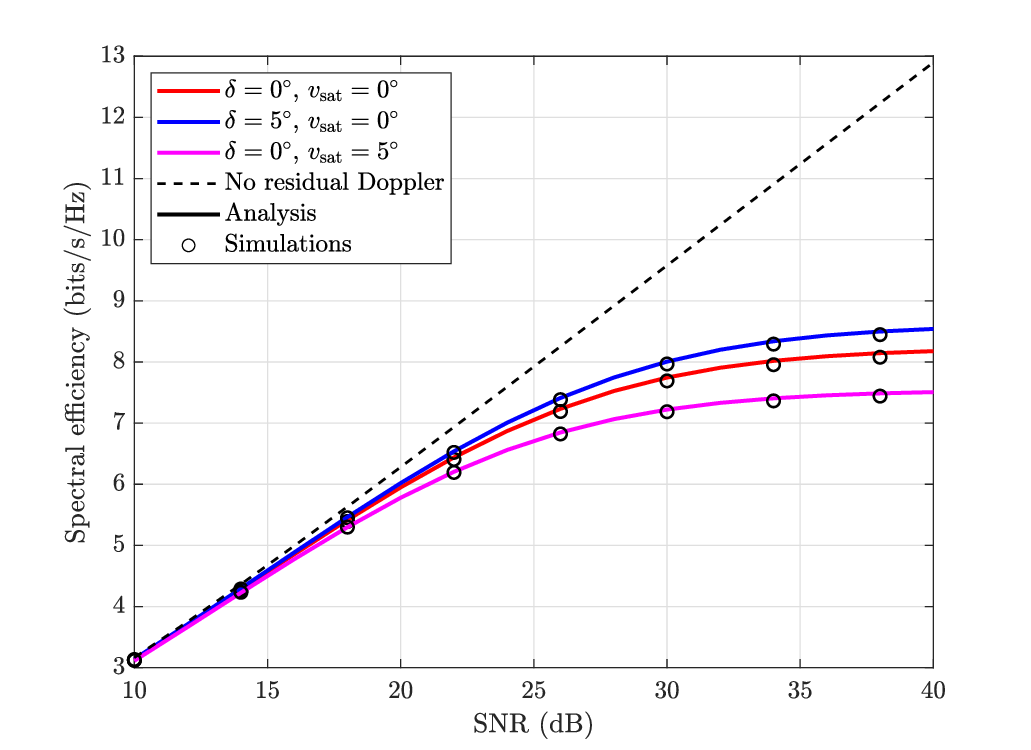}
\caption{SE at the UE with maximum residual Doppler, evaluated at the edge subcarrier ($n=N/2-1$), for $\phi_u=5^\circ$ and different satellite track configurations. \vspace{-0.5cm}
 }
\label{fig:se_edge_snr}
\end{figure}

In Fig.~\ref{fig:SE_av}, we plot the averaged ergodic SE of the
maximum-Doppler UE against the average received SNR and compare the results with the
residual-Doppler-free reference. At low and moderate SNR, i.e., up to $\xi\approx20$\,dB, the curves are
very close to  that reference, indicating that the impact of residual Doppler is negligible at low SNR. At higher SNR, however, the residual Doppler causes the curves to saturate.
At SNR $\xi=40$\,dB, the three configurations achieve $10.15$, $9.86$, and
$9.31$\,bits/s/Hz, respectively, compared with $12.85$\,bits/s/Hz in the
absence of residual Doppler, which corresponds to a loss of $2.7$--$3.5$\,bits/s/Hz. 
This is the saturation predicted by Remark~\ref{rem:SE_limits}: the link
becomes interference limited and the SE approaches the asymptotic value in
\eqref{eq:SE_ceiling}, so that further transmit power brings no gain. Futheremore, the
analysis of Theorem~\ref{thm:SE_worst}  matches the simulation at every point.
Fig.~\ref{fig:se_edge_snr} shows the SE at the edge subcarrier and compares it with the no residual Doppler case. The interference caused by the Doppler shifts overtakes the noise at
a lower SNR at the band edge, and SE degradation of 4.5 to 5.5 bps/Hz at SNR $40$ dB. This further illustrates  the SE degrades, due to residual Doppler, as the spectral distance from the band center increases. 

\begin{figure}[!t]
\centering
\includegraphics[width=0.9\columnwidth]{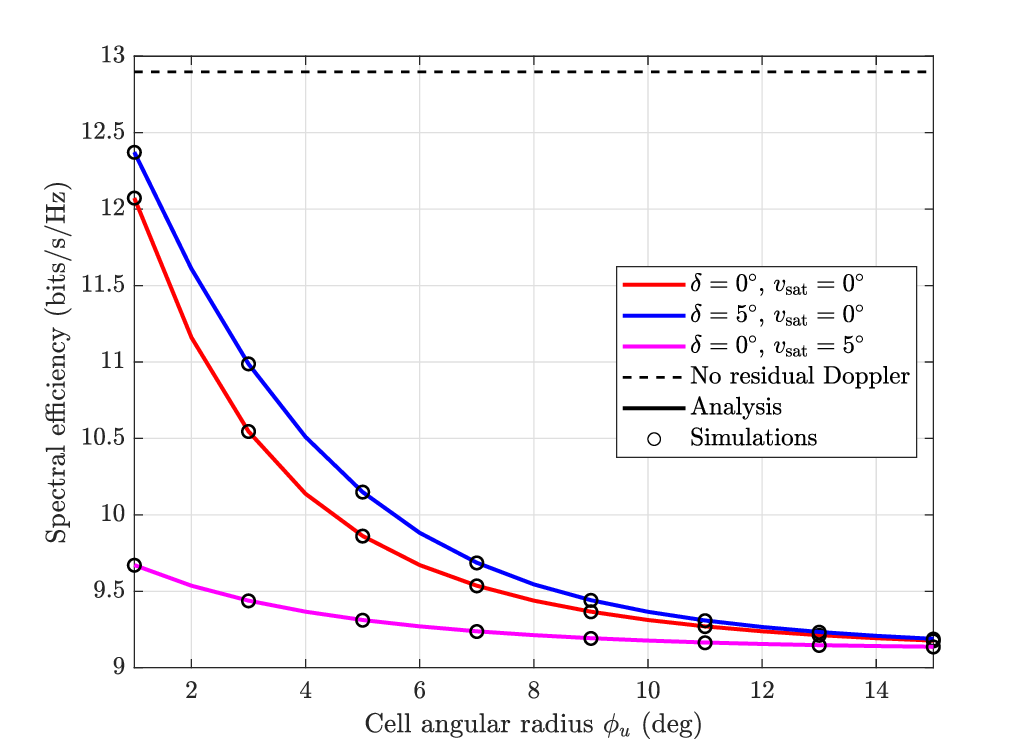}
\caption{Average SE versus the cell angular radius $\phi_u$ at the UE with maximum residual Doppler  for  SNR $\xi=40$ dB and different satellite track configurations. 
\vspace{-0.5cm}
}
\label{fig:SE_vs_phi_av}
\end{figure}

\begin{figure}[!t]
\centering
\includegraphics[width=0.9\columnwidth]{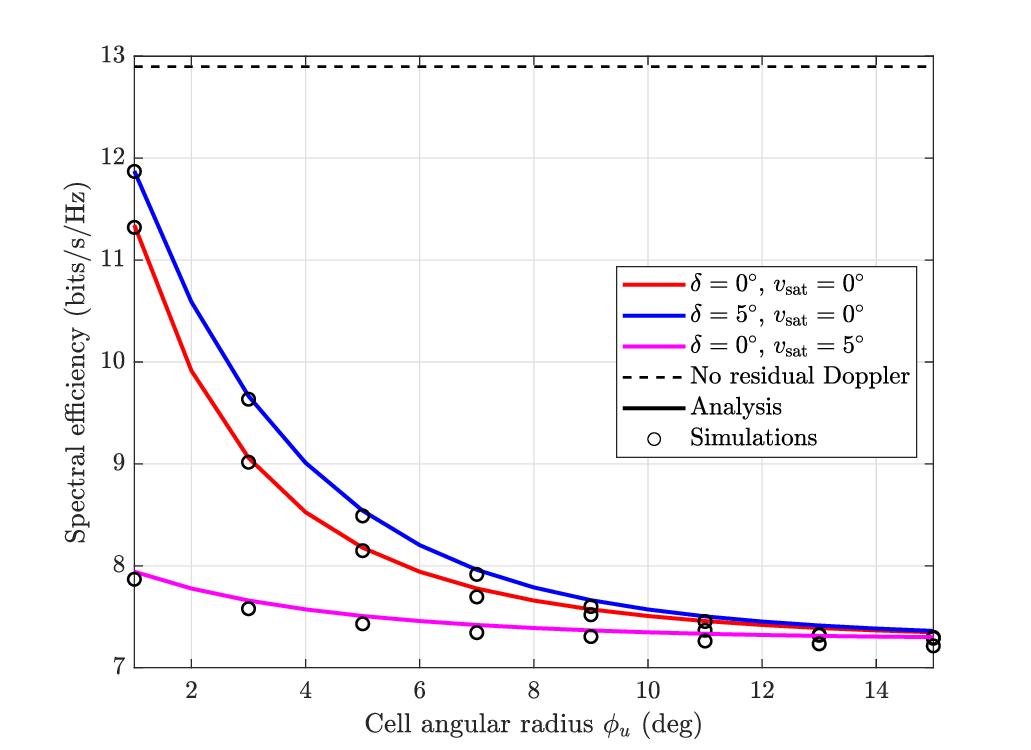}
\caption{SE versus the cell angular radius $\phi_u$ at the UE with maximum residual Doppler, evaluated at  $n=N/2-1$ for  SNR $\xi=40$ dB and different satellite track configurations.
\vspace{-0.4cm}
}
\label{fig:SE_vs_phi}
\end{figure}

Fig.~\ref{fig:SE_vs_phi_av} plots the average SE as a function of  the cell angular
radius $\phiu$ at a fixed SNR $\xi=40$\,dB. For a satellite at closest approach, i.e., $v_{\textrm{sat}}=0^\circ$, the SE falls steeply with cell
size.  Compared to the no residual Doppler case, the SE drops by $0.8$ to about $3.7$\,bits/s/Hz for $\delta=0$ and by $0.5$ to about $3.7$\,bits/s/Hz for $\delta=5^\circ$   as
$\phiu$ grows from $1^\circ$ to $15^\circ$. For $v_{\rm sat}=5^\circ$, the SE is degraded compared to $v_{\rm sat}=0^\circ$, and the effect of $\phi_u$ is minimal.  Similarly, the results in Fig. \ref{fig:SE_vs_phi} demonstrate the SE at the edge subcarrier and compare it with the no
residual Doppler case. This figure shows that at the edge band, the effect of residual Doppler can degrade the SE by 5.6 bits/s/Hz at large cell size, $\phi_u=15^\circ$. Both Figs. \ref{fig:SE_vs_phi_av} and \ref{fig:SE_vs_phi} 
establish that beam subdivision affects only while the satellite is near the
closest-approach point of the cell.  This highlights the importance of coordinating cell size
with the pass geometry rather than fixing it once for the constellation.



\vspace{-0.3cm}
\section{Conclusions}
\label{sec:conclusion}
In this paper, we developed a  statistical framework to characterize the impact of residual Doppler on wideband OFDM-based LEO satellite communication systems. 
By introducing a satellite-track-aligned coordinate system, we derived a new joint spatial distribution of the user coordinates while preserving the statistical dependence between the instantaneous and minimum satellite–user central angles. Using this spatial characterization, we derived analytical expressions for the  C/I distribution under Nakagami fading and developed tractable approximations based on two-dimensional GL quadrature. Moreover, we identified the user experiencing the maximum residual Doppler within the coverage cell and characterized its C/I distribution and ergodic SE.
The numerical results showed the accuracy of the developed framework under different satellite track configurations as well as different coverage cell sizes. Moreover, the analytical and simulation results revealed that residual Doppler introduces a pronounced frequency-dependent performance degradation, with subcarriers farther from the band center generally experiencing more severe ICI.  At high SNRs, the system becomes interference-limited, leading to SE saturation despite further increases in transmit power. The results also demonstrated that reducing the coverage-cell size can substantially alleviate performance degradation when the satellite is near its closest-approach point to the cell center. However, such an approach becomes ineffective as the satellite moves farther along its ground track. Finally, the developed analytical framework provides a foundation for beam management and geometry-aware Doppler compensation techniques in future broadband non-terrestrial networks.
\appendices
\section{Proof of Lemma 2}
\label{proofLema2}
For $i\in\{1,2\}$, the  position corresponding to
$P_i(u,v)$ is $r_{\rm e}\mathbf p_i(u,v)$. Its surface Jacobian is
\begin{align}
\!\!\!\!\!\!J_i(u,v)
=
\left\|
\frac{\partial\!\left(r_{\rm e}\mathbf p_i(u,v)\right)}{\partial u}
\times
\frac{\partial\!\left(r_{\rm e}\mathbf p_i(u,v)\right)}{\partial v}
\right\|
=r_{\rm e}^{2}\cos u .
\label{eq:surface_jacobian}
\end{align}
Hence, an infinitesimal coordinate element $du\,dv$ at either point
corresponds to the spherical surface-area element
\begin{equation}
dA_i=r_{\rm e}^{2}\cos u\,du\,dv.
\label{eq:surface_element}
\end{equation}
The coverage cell has area
$A_{\rm u}=2\pi r_{\rm e}^{2}(1-\cos\phiu)$. 
Because the UEs are uniformly distributed over the area, a very 
small  area $dA_i$ has probability $dA_i/A_{\rm u}$. 
To identify the corresponding coordinate density, fix a point
$(u,v)$ for which  $P_i(u,v)$ lies in the interior of the cell and,
for $\Delta u,\Delta v>0$, define
\begin{equation}
\mathcal R_{\Delta}(u,v)
=
[u,u+\Delta u]\times[v,v+\Delta v].
\label{eq:R_delta}
\end{equation}
Let $\mathcal S_{i,\Delta}(u,v)$ denote the spherical patch corresponding to  $\mathcal R_{\Delta}(u,v)$. Then, 
\begin{align}
\Pr\!\left\{P\in\mathcal S_{i,\Delta}(u,v)\right\}
&=
\frac{1}{A_{\rm u}}
\iint_{\mathcal R_{\Delta}(u,v)}
J_i(u',v')\,du'\,dv'
\nonumber\\
&=
\frac{1}{A_{\rm u}}
\iint_{\mathcal R_{\Delta}(u,v)}
r_{\rm e}^{2}\cos u'\,du'\,dv'.
\label{eq:branch_patch_probability}
\end{align}
Therefore, the density contribution of $P_i(u,v)$ is
\begin{align}
g_i(u,v)
&=
\lim_{\Delta u,\Delta v\to0}
\frac{
\Pr\!\left\{P\in\mathcal S_{i,\Delta}(u,v)\right\}
}{
\Delta u\,\Delta v
}
\nonumber\\
&=
\frac{r_{\rm e}^{2}\cos u}{A_{\rm u}}
=
\frac{\cos u}{2\pi(1-\cos\phiu)}.
\label{eq:single_branch_pdf}
\end{align}
Both points have the same surface Jacobian, so their individual density
contributions are identical. Define
$g(u)
=
\frac{\cos u}{2\pi(1-\cos\phiu)}$.
From \eqref{eq:Lambda12} and \eqref{eq:alpha12}, whenever both $\alpha_1(u)$
and $\alpha_2(u)$ are defined, we have 
$\alpha_2(u)\le\alpha_1(u)$.
Consider first $0\le\delta<\phiu$. By \eqref{eq:upperbound}, $P_2(u,v)$ can
lie in the coverage cell only if $0\le u\le\phiu-\delta$, whereas $P_1(u,v)$ can lie in
the cell for $0\le u\le\phiu+\delta$. 
Thus, for
$0\le u\le\phiu-\delta$ and $|v|\le\alpha_2(u)$, both
$P_1(u,v)$ and $P_2(u,v)$ lie inside the cell. These are two distinct
preimages for $u>0$, and their probabilities add.  Consequently,
\begin{eqnarray}
\pdf{u,v}(u,v)=2g(u)
=\frac{\cos u}{\pi(1-\cos\phiu)}.
\end{eqnarray}
For the same range of $u$, if
$\alpha_2(u)<|v|\le\alpha_1(u)$, only $P_1(u,v)$ lies in the cap, and
therefore
\begin{eqnarray}
\pdf{u,v}(u,v)=g(u)
=\frac{\cos u}{2\pi(1-\cos\phiu)}.
\end{eqnarray}
For $\phiu-\delta<u\le\phiu+\delta$, the condition
$u+\delta\le\phiu$ is not met, so $P_2(u,v)$ cannot belong to the cell.
However, $|u-\delta|\le\phiu$ still permits $P_1(u,v)$, and for
$|v|\le\alpha_1(u)$ its contribution is again $g(u)$. This establishes
\eqref{eq:fUV_cross}.

For $\delta\ge\phiu$,
only $P_1(u,v)$ lies in the cell, and 
the condition $|u-\delta|\le\phiu$ for $P_1(u,v)$ gives
$\delta-\phiu\le u\le\delta+\phiu$, and its  along-track
coordinates satisfy $|v|\le\alpha_1(u)$. The density is therefore $g(u)$
on this region, which proves
\eqref{eq:fUV_nocross}. 

\section{Proof of Theorem 2}
\label{proofTheorem2}
We first transfer each double integral in \eqref{eq:CDF_CI_cross} and
\eqref{eq:CDF_CI_nocross} into a common form. For an interval $[a,b]$ and a
 function $\alpha(\cdot)$ that is continuous and nonnegative on $[a,b]$,
define
\begin{equation}
\mathcal{J}_{n,r}(a,b;\alpha)\triangleq
\int_{a}^{b}\cos u\int_{-\alpha(u)}^{\alpha(u)}
\mathcal{M}_{n,r}(u,v;\gamma,v_{\rm sat})\,dv\,du .
\label{eq:J_def}
\end{equation}
Applying the change of variables $v=\alpha(u)s$ to the inner integral, with
$dv=\alpha(u)\,ds$, and then
\begin{equation}
u(t)=\frac{b-a}{2}\,t+\frac{a+b}{2},\qquad du=\frac{b-a}{2}\,dt,
\label{eq:u_map}
\end{equation}
to the outer integral maps the integration domain onto $[-1,1]^2$ and yields
\begin{equation}
\mathcal{J}_{n,r}(a,b;\alpha)=\frac{b-a}{2}\int_{-1}^{1}\!\int_{-1}^{1}f_{n,r}(t,s)\,ds\,dt,
\label{eq:J_square}
\end{equation}
where
\begin{equation}
f_{n,r}(t,s)=\cos u(t)\,\alpha\big(u(t)\big)\,
\mathcal{M}_{n,r}\big(u(t),\alpha(u(t))\,s;\gamma,v_{\rm sat}\big).
\label{eq:f_def}
\end{equation}
Note that if $\alpha(u)=0$ for some $u$, then both the inner integral in
\eqref{eq:J_def} and the integrand in \eqref{eq:f_def} vanish at that $u$; hence,
\eqref{eq:J_square} remains valid. Applying the $L_u$-point GL rule in $t$ and the
$L_v$-point GL rule in $s$ to \eqref{eq:J_square} gives
\begin{align}
\mathcal{J}_{n,r}(a,b;\alpha)
&\approx \frac{b-a}{2}\sum_{i=1}^{L_u}w_i\cos u_i\,\alpha(u_i) \nonumber\\
&\quad\times\sum_{j=1}^{L_v}\tilde{w}_j\,
\mathcal{M}_{n,r}\big(u_i,\alpha(u_i)\tilde{t}_j;\gamma,v_{\rm sat}\big),
\label{eq:J_GL}
\end{align}
where $u_i=u(t_i)$ follows from \eqref{eq:u_map}. For the three intervals that
appear in \eqref{eq:CDF_CI_cross} and \eqref{eq:CDF_CI_nocross}, \eqref{eq:u_map}
gives $u_i^{(1)}=\frac{\phiu-\delta}{2}(1+t_i)$ for $[0,\phiu-\delta]$, $u_i^{(2)}=\delta\,t_i+\phiu$ for $[\phiu-\delta,\phiu+\delta]$, and $u_i^{(3)}=\phiu\,t_i+\delta$ for $[\delta-\phiu,\delta+\phiu]$. The derivatives $du_i/dt_i$ corresponding to the three intervals are $\frac{\phiu-\delta}{2}$, $\delta$, and $\phiu$, respectively. Using \eqref{eq:J_def}, the CDFs in \eqref{eq:CDF_CI_cross} and
\eqref{eq:CDF_CI_nocross} can be, respectively, rewritten as
\begin{align}
\cdf{\Gamma_n}(\gamma)
&=\frac{1}{2\pi(1-\cos\phiu)}\sum_{r=0}^{m}\binom{m}{r}(-1)^r
\Big[\mathcal{J}_{n,r}(0,\phiu-\delta;\alpha_1) \nonumber\\
&\!\!\!\!\!\!\!\!\!\!\!\!+\mathcal{J}_{n,r}(0,\phiu-\delta;\alpha_2)
+\mathcal{J}_{n,r}(\phiu-\delta,\phiu+\delta;\alpha_1)\Big],
\label{eq:CDF_cross_J}
\end{align}
for $0\le\delta<\phiu$, and
\begin{align}
\cdf{\Gamma_n}(\gamma)
&=\frac{1}{2\pi(1-\cos\phiu)} \nonumber\\
&\quad\times\sum_{r=0}^{m}\binom{m}{r}(-1)^r
\mathcal{J}_{n,r}(\delta-\phiu,\delta+\phiu;\alpha_1),
\label{eq:CDF_nocross_J}
\end{align}
for $\delta\geq\phiu$. Substituting \eqref{eq:J_GL} into \eqref{eq:CDF_cross_J} and
\eqref{eq:CDF_nocross_J} yields \eqref{eq:CDF_CI_cross_GL} and
\eqref{eq:CDF_CI_nocross_GL}, respectively.

\section{Proof of Proposition 1}
\label{poofPropostion1}
By symmetry in $v$, we consider $v_{\rm sat}\le0$, so that the farthest
along-track point is $v=\alpha_1(u)$. 
By 
\eqref{eq:visibility}, every UE in the cell sees the satellite above the horizon,
i.e., $\cos u\cos(v-v_{\rm sat})>q$ on the whole cell. We use two monotonicity facts
that follow from differentiating \eqref{eq:zeta_uv} for
$0\le v-v_{\rm sat}<\pi/2$.
\\
(F1) $\zeta(u,v;v_{\rm sat})$ decreases with $u$ for fixed $v$:
\begin{align}
\frac{\partial\zeta(u,v;v_{\rm sat})}{\partial u}
&=-\varrho\sin u\sin(v-v_{\rm sat}) \nonumber\\
&\!\!\!\!\!\!\!\!\!\!\!\!\!\!\!\times\frac{1+q^2-q\cos u\cos(v-v_{\rm sat})}{\big(1+q^2-2q\cos u\cos(v-v_{\rm sat})\big)^{3/2}}\le0,
\label{eq:dzdu}
\end{align}
with equality at $u=0$.
\\
(F2) $\zeta(u,v;v_{\rm sat})$ increases with $|v-v_{\rm sat}|$ for fixed $u$:
\begin{align}
\frac{\partial\zeta(u,v;v_{\rm sat})}{\partial v}
&=\varrho\,\big(1+q^2-2q\cos u\cos(v-v_{\rm sat})\big)^{-3/2} \nonumber\\
&\!\!\!\!\!\!\!\!\!\times\Big[(1+q^2)\cos u\cos(v-v_{\rm sat}) \nonumber\\
&\!\!\!\!\!\!\!\!\!-q\cos^2u\cos^2(v-v_{\rm sat})-q\cos^2u\Big]>0,
\label{eq:dzdv}
\end{align}
 By \eqref{eq:fUV_cross},
\eqref{eq:fUV_nocross}, and $\alpha_2(u)\le\alpha_1(u)$, the cell is
$\{\max(0,\delta-\phiu)\le u\le\delta+\phiu,\ |v|\le\alpha_1(u)\}$. For fixed $u$,
the value of $v$ farthest from $v_{\rm sat}$ is $v=\alpha_1(u)$, so (F2) gives
the second equality in \eqref{eq:worst_reduction}.

For the case $\delta=0$,  $\alpha_1(u)=\alpha(u)$ decreases from $\alpha(0)=\phiu$
by \eqref{eq:alpha_center}. Hence, by (F1) and then (F2),
$\zeta(u,\alpha(u);v_{\rm sat})\le\zeta(0,\alpha(u);v_{\rm sat})\le\zeta(0,\phiu;v_{\rm sat})$,
so $u^\star=0$, and evaluating \eqref{eq:zeta_uv} at $(0,\phiu)$ gives
\eqref{eq:zeta_max_center}.

For the case $\delta>0$,  if $\delta>\phiu$, then $u\ge\delta-\phiu>0$. Otherwise,
consider $\zeta(u,\alpha_1(u);v_{\rm sat})$ along the boundary. Its right
derivative at $u=0$ is
$\partial\zeta(u,\alpha_1(u);v_{\rm sat})/\partial u+(\partial\zeta(u,\alpha_1(u);v_{\rm sat})/\partial v)\,\alpha_1'(0^+)$. The first
term is zero by \eqref{eq:dzdu}, the second factor $\partial\zeta(u,\alpha_1(u);v_{\rm sat})/\partial v$ is
positive by (F2), and differentiating \eqref{eq:Lambda12} gives
$\alpha_1'(0^+)=\tan\delta/\sin\alpha_1(0)>0$ (or $+\infty$ if $\delta=\phiu$).
Thus $\zeta(u,\alpha_1(u);v_{\rm sat})$ increases just to the right of $u=0$, and
$u^\star>0$.

For the case $v_{\rm sat}=0$, $\delta>0$,  using $\cos\alpha_1(u)=\Lambda_1(u)$ from
\eqref{eq:Lambda12} in \eqref{eq:zeta_uv} and substituting
$y=(\sin u-\sin\delta\cos\phiu)/(\sin\phiu\cos\delta)$, which increases with $u$,
gives
\begin{equation}
\zeta^2(u,\alpha_1(u);0)=\frac{\varrho^2\sin\phiu}{2q\sin\delta}\cdot\frac{1-y^2}{\kappa+y},
\label{eq:zeta_y}
\end{equation}
with $\kappa>1$ in \eqref{eq:kappa}. Setting the derivative to zero gives
$y^2+2\kappa y+1=0$, whose only root in $(-1,1)$ is
$y^\star=-(\kappa-\sqrt{\kappa^2-1})$. 
Inverting $y^\star$ gives \eqref{eq:ustar_closed}, and
since $(1-y^{\star2})/(\kappa+y^\star)=2(\kappa-\sqrt{\kappa^2-1})$,
\eqref{eq:zeta_y} gives \eqref{eq:zeta_max_closed}.

\bibliographystyle{IEEEtran}
\bibliography{references_cleaned.bib}

@article{tanash2026performance,
  title={Performance Analysis of LEO-Terrestrial Systems in Presence of Doppler Effect},
  author={Tanash, Islam M and Gonz{\'a}lez-Prelcic, Nuria and Wichman, Risto},
  journal={IEEE Wireless Commun. Lett.},
  year    = {Jul. 2026},
  pages={4205--4209},
  volume = {15}  
}

@article{tanash2025statistical,
  title={Statistical modeling for accurate characterization of Doppler effect in {LEO}-terrestrial networks},
  author={Tanash, Islam M and Wichman, Risto and Gonz{\'a}lez-Prelcic, Nuria},
  journal={IEEE Trans. Aerosp. Electron. Syst.},
  year={2026},
  pages={1150--1163},
  volume={62},
  publisher={IEEE}
}

@article{park2023tractable,
  author  = {Park, Jeonghun and Choi, Jinseok and Lee, Namyoon},
  title   = {A Tractable Approach to Coverage Analysis in Downlink Satellite Networks},
  journal = {IEEE Trans. Wireless Commun.},
  volume  = {22},
  number  = {2},
  pages   = {793--807},
  month   = feb,
  year    = {2023},
  doi     = {10.1109/TWC.2022.3198103}
}

@article{lee2025clustered,
  author  = {Lee, Miyeon and Kim, Sucheol and Kim, Minje and Jung, Dong-Hyun and Choi, Junil},
  title   = {Analyzing Downlink Coverage in Clustered Low Earth Orbit Satellite Constellations: A Stochastic Geometry Approach},
  journal = {IEEE Trans. Commun.},
  volume  = {73},
  number  = {11},
  pages   = {12174--12188},
  month   = nov,
  year    = {2025},
  doi     = {10.1109/TCOMM.2025.3562517}
}

@article{okati2022nonhomogeneous,
  author  = {Okati, Niloofar and Riihonen, Taneli},
  title   = {Nonhomogeneous Stochastic Geometry Analysis of Massive {LEO} Communication Constellations},
  journal = {IEEE Trans. Commun.},
  volume  = {70},
  number  = {3},
  pages   = {1848--1860},
  month   = mar,
  year    = {2022},
  doi     = {10.1109/TCOMM.2022.3143131}
}

@article{yang2025noma,
  author  = {Yang, Shizhao and Zhu, Yongxu and Dobre, Octavia A. and Karagiannidis, George K. and Ding, Zhiguo},
  title   = {Performance Analysis for {NOMA}-Assisted {LEO} Communications: A Two-Dimensional Stochastic Geometric Approach},
  journal = {IEEE Trans. Wireless Commun.},
  volume  = {24},
  number  = {5},
  pages   = {3822--3836},
  month   = may,
  year    = {2025},
  doi     = {10.1109/TWC.2025.3542359}
}

@article{zhang2026localdelay,
  author  = {Zhang, Jin and Xu, Lexi and Wei, Haichao and Deng, Na and Zhao, Nan and Nallanathan, Arumugam},
  title   = {Local Delay in {LEO} Satellite Mega-Constellations},
  journal = {IEEE Trans. Wireless Commun.},
  volume  = {25},
  pages   = {5141--5154},
  year    = {Oct. 2026},
  doi     = {10.1109/TWC.2025.3616286}
}

@techreport{3gpp38811,
  author      = {{3GPP}},
  title       = {Study on New Radio ({NR}) to Support Non-Terrestrial Networks},
  institution = {3rd Generation Partnership Project (3GPP)},
  type        = {Technical Report},
  number      = {TR 38.811, V15.4.0},
  month       = sep,
  year        = {2020}
}

@article{wang2006performance,
  author  = {Wang, Tiejun and Proakis, John G. and Masry, Elias and Zeidler, James R.},
  title   = {Performance Degradation of {OFDM} Systems Due to {D}oppler Spreading},
  journal = {IEEE Trans. Wireless Commun.},
  volume  = {5}, number = {6}, pages = {1422--1432}, month = jun, year = {2006}
}

@article{ali1998doppler,
  author  = {Ali, Irfan and Al-Dhahir, Naofal and Hershey, John E.},
  title   = {Doppler Characterization for {LEO} Satellites},
  journal = {IEEE Trans. Commun.},
  volume  = {46}, number = {3}, pages = {309--313}, month = mar, year = {1998}
}

@article{Hamdi2010,
  author  = {Hamdi, Khairi Ashour},
  title   = {A Useful Lemma for Capacity Analysis of Fading Interference Channels},
  journal = {IEEE Trans. Commun.},
  volume  = {58}, number = {2}, pages = {411--416}, month = feb, year = {2010}
}

@article{alzer1997some,
  title={On some inequalities for the incomplete gamma function},
  author={Alzer, Horst},
  journal={Math. Comput.},
  volume={66},
  number={218},
  pages={771--778},
  year={1997}
}

@article{andrews2016modeling,
  title={Modeling and analyzing millimeter wave cellular systems},
  author={Andrews, Jeffrey G and Bai, Tianyang and Kulkarni, Mandar N and Alkhateeb, Ahmed and Gupta, Abhishek K and Heath, Robert W},
  journal={IEEE Trans. Commun.},
  volume={65},
  number={1},
  pages={403--430},
  year={Jan. 2017},
  publisher={IEEE}
}

@techreport{3gpp38821,
  author      = {{3GPP}},
  title       = {Solutions for {NR} to support non-terrestrial networks ({NTN})},
  institution = {3rd Generation Partnership Project (3GPP)},
  type        = {Technical Report},
  number      = {TR 38.821, V16.1.0},
  month       = may,
  year        = {2021}
}

@article{pollet1995ber,
  author  = {Pollet, Thierry and Van Bladel, Mark and Moeneclaey, Marc},
  title   = {{BER} sensitivity of {OFDM} systems to carrier frequency offset
             and {W}iener phase noise},
  journal = {IEEE Trans. Commun.},
  volume  = {43},
  number  = {2/3/4},
  pages   = {191--193},
  month   = feb # {/} # mar # {/} # apr,
  year    = {1995}
}

@inproceedings{russell1995interchannel,
  author    = {Russell, Mark and St{\"u}ber, Gordon L.},
  title     = {Interchannel interference analysis of {OFDM} in a mobile
               environment},
  booktitle = {Proc. IEEE Veh. Technol. Conf. (VTC)},
  address   = {Chicago, IL, USA},
  pages     = {820--824},
  month     = jul,
  year      = {1995}
}

@article{darwish2022leo,
  author  = {Darwish, Tasneem  and Karabulut Kurt, Gunes and
             Yanikomeroglu, Halim and Bellemare, Michel and
             Lamontagne, Guillaume},
  title   = {{LEO} satellites in {5G} and beyond networks: A review from a
             standardization perspective},
  journal = {IEEE Access},
  volume  = {10},
  pages   = {35040--35060},
  year    = {Apr. 2022}
}

@article{abdelsadek2023future,
  author  = {Abdelsadek, Mohammed  and Chaudhry, Aizaz U. and
             Darwish, Tasneem and Erdo{\u{g}}an, Eylem and
             Karabulut Kurt, Gunes and Madoery, Pablo G. and
             Ben Yahia, Olfa and Yanikomeroglu, Halim},
  title   = {Future space networks: Toward the next giant leap for humankind},
  journal = {IEEE Trans. Commun.},
  volume  = {71},
  number  = {2},
  pages   = {949--1007},
  month   = feb,
  year    = {2023},
  doi     = {10.1109/TCOMM.2022.3228611}
}

@article{kodheli2021satellite,
  author  = {Kodheli, Oltjon and \textit{et al}},
  title   = {Satellite communications in the new space era: A survey and
             future challenges},
  journal = {IEEE Commun. Surveys Tuts.},
  volume  = {23},
  number  = {1},
  pages   = {70--109},
  year    = {2021}
}

@article{giordani2021ntn,
  author  = {Giordani, Marco and Zorzi, Michele},
  title   = {Non-terrestrial networks in the {6G} era: Challenges and
             opportunities},
  journal = {IEEE Netw.},
  volume  = {35},
  number  = {2},
  pages   = {244--251},
  month   = mar # {/} # apr,
  year    = {2021}
}

@article{perezneira2019hts,
  author  = {P{\'e}rez-Neira, Ana I. and V{\'a}zquez, Miguel {\'A}ngel and
             Shankar, M. R. Bhavani and Maleki, Sina and Chatzinotas, Symeon},
  title   = {Signal processing for high-throughput satellites: Challenges in
             new interference-limited scenarios},
  journal = {IEEE Signal Process. Mag.},
  volume  = {36},
  number  = {4},
  pages   = {112--131},
  month   = jul,
  year    = {2019}
}

@article{leyvamayorga2020leo,
  author  = {Leyva-Mayorga, Israel and Soret, Beatriz and R{\"o}per, Maik and
             W{\"u}bben, Dirk and Matthiesen, Bho and Dekorsy, Armin and
             Popovski, Petar},
  title   = {{LEO} small-satellite constellations for {5G} and beyond-{5G}
             communications},
  journal = {IEEE Access},
  volume  = {8},
  pages   = {184955--184964},
  year    = {2020}
}

@article{zhang2026sagin,
  author  = {Zhang, Chao and Li, Kunlun and Xu, Chao and
             Yang, Lie-Liang and Hanzo, Lajos},
  title   = {Space-air-ground-integrated networks: The {BER} vs. residual
             delay and {D}oppler analysis},
  journal = {IEEE Open J. Veh. Technol.},
  year    = {Apr. 2026},
  volume = {7},
  pages = {1351--1367}
  
}

@book{maral2020satellite,
  author    = {Maral, G{\'e}rard and Bousquet, Michel and Sun, Zhili},
  title     = {Satellite Communications Systems: Systems, Techniques and
               Technology},
  edition   = {6th},
  publisher = {John Wiley \& Sons},
  year      = {2020}
}

@article{wang2026beamforming,
  author  = {Wang, Zhaolin and Ouyang, Chongjun and Liu, Yuanwei},
  title   = {Beamforming design for continuous aperture array ({CAPA})-based {MIMO} systems},
  journal = {IEEE Trans. Wireless Commun.},
  volume  = {25},
  pages   = {2167--2182},
  year    = {2026},
}

@article{zia2022effects,
  author  = {Zia, Muhammad Saad and Blough, Douglas M. and Weitnauer, Mary Ann},
  title   = {Effects of {SNR}-dependent beam alignment errors on millimeter-wave cellular networks},
  journal = {IEEE Trans. Veh. Technol.},
  volume  = {71},
  number  = {5},
  pages   = {5216--5230},
  month   = may,
  year    = {2022},
}

@book{zwillinger2002crc,
  title={{CRC} standard mathematical tables and formulae},
  author={Zwillinger, Daniel},
  year={2002},
  publisher={CRC press}
}

@article{alhourani2024doppler,
  author  = {Al-Hourani, Akram and Al Homssi, Bassel},
  title   = {{D}oppler shift distribution in satellite constellations},
  journal = {IEEE Commun. Lett.},
  volume  = {28},
  number  = {9},
  pages   = {2131--2135},
  month   = sep,
  year    = {2024}
}

@inproceedings{khan2020stochastic,
  author    = {Khan, Talha Ahmed and Afshang, Mehrnaz},
  title     = {A stochastic geometry approach to {D}oppler characterization in a {LEO} satellite network},
  booktitle = {Proc. IEEE Int. Conf. Commun. (ICC)},
  pages     = {1--6},
  year      = {2020}
}

@article{kodheli2019uplink,
  author  = {Kodheli, Oltjon and Andrenacci, Stefano and Maturo, Nicola
             and Chatzinotas, Symeon and Zimmer, Frank},
  title   = {An uplink {UE} group-based scheduling technique for {5G} {mMTC} systems over {LEO} satellite},
  journal = {IEEE Access},
  volume  = {7},
  pages   = {67413--67427},
  year    = {2019}
}

@article{vilar1991analysis,
  author  = {Vilar, Enric and Austin, J.},
  title   = {Analysis and correction techniques of {D}oppler shift for non-geosynchronous communication satellites},
  journal = {Int. J. Satell. Commun.},
  volume  = {9},
  number  = {2},
  pages   = {123--136},
  year    = {1991}
}

@article{ru2026coverage,
  author  = {Ru, Juanjuan and Wang, Ruibo and Alouini, Mohamed-Slim},
  title   = {Coverage and Rate Analysis of Follower-Based {LEO} Satellite Networks: A Stochastic Geometry Approach},
  journal = {IEEE Trans. Wireless Commun.},
  volume  = {25},
  pages   = {12662--12675},
  year    = {Feb. 2026},
}

@article{ying2026modeling,
  author  = {Ying, Ming and Chen, Xiaoming and Qi, Qiao and Xu, Yichao},
  title   = {Modeling and Analysis for Multiple-Layer {LEO} Satellite {Internet of Things} Constellations},
  journal = {IEEE Trans. Wireless Commun.},
  volume  = {25},
  pages   = {13729--13745},
  year    = {Mar. 2026},
}

\end{document}